\ifdefined\pdfoutput\pdfoutput=1\fi
\documentclass[a4paper,onecolumn,11pt,unpublished,noarxiv]{quantumarticle}

\usepackage[T1]{fontenc}
\usepackage{graphicx}
\usepackage{amssymb}
\usepackage{amsfonts}
\usepackage{mathtools}
\usepackage{amsthm}
\usepackage{dsfont}
\usepackage{booktabs}
\usepackage{makecell}
\usepackage{xcolor}
\usepackage{adjustbox}
\usepackage{placeins}
\usepackage{hyperref}

\graphicspath{{figures/}}

\theoremstyle{plain}
\newtheorem{theorem}{Theorem}[section]
\newtheorem{proposition}[theorem]{Proposition}
\newtheorem{lemma}[theorem]{Lemma}
\newtheorem{corollary}[theorem]{Corollary}
\theoremstyle{definition}
\newtheorem{definition}[theorem]{Definition}
\newtheorem{remark}[theorem]{Remark}
\newtheorem{example}[theorem]{Example}

\def\eye{\mathds{1}}
\newcommand{\ultsim}{\texorpdfstring{\textsc{ultsim}}{ultsim}}
\newcommand{\stim}{\texorpdfstring{\textsc{stim}}{stim}}
\newcommand{\Dx}[1]{D^{x}_{#1}}
\newcommand{\Dz}[1]{D^{z}_{#1}}
\newcommand{\Zhat}[1]{\widehat{Z}_{#1}}
\newcommand{\Xhat}[1]{\widehat{X}_{#1}}
\newcommand{\Ycount}{\mathrm{Y}}
\providecommand{\ket}[1]{\lvert #1\rangle}
\providecommand{\bra}[1]{\langle #1\rvert}
\def\ketbra#1#2{{\vert#1\rangle\!\langle#2\vert}}
\providecommand{\tr}{\operatorname{tr}}

\newcommand{\benchfig}[2]{\IfFileExists{figures/#1.pdf}{\includegraphics[width=#2\linewidth]{figures/#1.pdf}}{\IfFileExists{figures/#1.png}{\includegraphics[width=#2\linewidth]{figures/#1.png}}{\fbox{\parbox{#2\linewidth}{\centering\vspace{2.5cm}figure #1: run make\_tables.py\vspace{2.5cm}}}}}}

\begin{document}

\title{\ultsim: an ultra-fast simulator of stabilizer circuits with measurement, built on canonical ZX rewriting}

\author{Aly Nasrallah}
\email{nasrallah.a@miriai.org}
\affiliation{Moscow Independent Research Institute of Artificial Intelligence, Moscow, Russia}

\author{Yaroslav Kholodov}
\email{ya.kholodov@innopolis.ru}
\affiliation{Moscow Independent Research Institute of Artificial Intelligence, Moscow, Russia}
\affiliation{Laboratory of Quantum Computing, Innopolis University, Kazan, Russia}

\begin{abstract}
\ultsim\ is a simulator of stabilizer circuits. Its algorithm is a set of ZX-calculus rules, implemented as written. Once oriented, the rules for Clifford conjugation of Pauli strings form a canonical rewrite system. We prove this and extend the system to computational-basis measurements and classically controlled Pauli corrections. It stays canonical with the outcomes kept as symbols, so one run of \ultsim\ covers every outcome branch and returns a complete set of independent detectors. Shots are sampled from the record of that run without simulating again. The rules act on one or two wires and change only Pauli boxes and scalars, so \ultsim\ applies them to all rows of a stabilizer configuration at once, in a few word operations on bit-packed columns. The columns of a configuration are the normal forms of the adjoint diagrams $U^\dagger Z_q U$ and $U^\dagger X_q U$. Their scalars are the expectation values of the back-propagated observables, so a deterministic measurement is a single read. A random measurement updates every column on its own, so consecutive collapses are applied in one pass. On a 120-thread server \ultsim\ measures every qubit of a $10^5$-qubit state in $21$ seconds against $2.2$ hours for the C++ simulator \stim, $386$ times faster, and $150$ times on a fully scrambled state. It measures every qubit of a $10^6$-qubit state in five hours, a run that extrapolates to months for \stim. On a laptop \ultsim\ measures every qubit after a $10^4$-qubit random circuit in under a second, $15$ times faster than \stim, and it is up to $31$ times faster on \stim's own benchmark circuits. One core carries a Pauli string through $2\times10^{12}$ gates on $10^{11}$ qubits in $33$ hours. \ultsim\ is ahead of \stim\ on every task and at every size tested, even where the margins are small. It is verified against the definitions of the rewrite system, dense state vectors, \stim\ and Qiskit.
\end{abstract}

\maketitle
\hypersetup{pdftitle={ultsim: an ultra-fast simulator of stabilizer circuits with measurement, built on canonical ZX rewriting}, pdfauthor={Aly Nasrallah, Yaroslav Kholodov}}

\section{Introduction}\label{sec:intro}

The Gottesman--Knill theorem states that circuits of Clifford gates and computational-basis measurements can be simulated classically in polynomial time~\cite{stabs,NC}. Aaronson and Gottesman gave the standard algorithm~\cite{AD04}: a tableau of $2n$ Pauli strings, the stabilizers and destabilizers of the state, updated in $\mathcal{O}(n)$ bit operations per gate and $\mathcal{O}(n^2)$ per measurement. Anders and Briegel traded this for a graph-state representation~\cite{Anders2006}. Gidney's \stim~\cite{Gid21} is the reference implementation of the tableau approach today: bit-packed, vectorized C++, with a Pauli-frame sampler for repeated shots, built for the quantum error correction community.

We start from a rewrite system of the ZX-calculus, and the simulator \ultsim\ is built from its rules. The ZX-calculus~\cite{CD,redgreen,Wet20,KW24} is sound for qubit quantum mechanics and complete for stabilizer quantum mechanics~\cite{Backens_2014}. Completeness does not give unique normal forms, and it does not imply confluence. The axioms are equations, and read as rewrite rules they apply in either direction, so rewriting need not terminate. Unique normal forms require an oriented rule set that terminates and is confluent. The simplification strategy of~\cite[Thm.~5.4]{Dun+20} terminates on all graph-like diagrams, and its Clifford output is a pseudo-normal form. McElvanney and Backens~\cite[Thm.~3.10]{MB22} give a canonical form for stabilizer diagrams from measurement-based quantum computing with Pauli flow, following the canonical form for stabilizer states of Hu and Khesin~\cite{HK22}. These forms are reached by a dedicated procedure.

In the ZX-calculus we write Clifford conjugation of a Pauli string $Q$ by the gates $C_1,\dots,C_t$ as the Heisenberg diagram $\lambda\,C_t\cdots C_1\,Q\,C_1^\dagger\cdots C_t^\dagger$, with a scalar $\lambda$. Pushing Pauli operators through the gates of such a diagram by ZX rewriting is standard~\cite[\S6.1.1]{KW24},~\cite{CK17}. Once the rules that do this are oriented (Table~\ref{tab:rules}), they form a canonical rewrite system. It strongly terminates, its normal forms are Pauli strings carrying a scalar, and every maximal rewrite sequence reaches the same normal form. No dedicated procedure is needed, because the order and choice of rewrites do not matter. A $t$-gate circuit takes at most $2t$ rewrites. The Heisenberg rules, and the claim that the resulting rewrite system is canonical, appeared in the preprint~\cite{BN23}. We give complete proofs, extend the system to computational-basis measurement and classically controlled corrections, and implement it as the simulator \ultsim.

The rules for measurement and classically controlled corrections act on \emph{configurations} of $2n$ such diagrams, the stabilizers and destabilizers of the state. The commutation tests and products that a measurement needs are carried out by rewrite rules as well. Two Pauli strings anticommute exactly when the rule that multiplies two different Pauli boxes fires an odd number of times while their product is rewritten. The system remains canonical when outcomes are kept as symbols. One rewriting of the circuit then covers every branch and returns a basis of its detectors, the parities of outcomes that are fixed in the absence of noise. A circuit of $t$ gates and $m$ measurements on $n$ qubits takes $\mathcal{O}(t\cdot n+m\cdot n^2)$ rewrites (Theorem~\ref{theorem:gk}), so the Gottesman--Knill theorem follows by rewriting. Kissinger and van de Wetering prove a diagrammatic Gottesman--Knill theorem by another route, a simplification in which each rewrite removes a spider~\cite[\S\S5.2--5.4]{KW24}. Interleaved with stabilizer decompositions, that simplification also simulates circuits with non-Clifford gates~\cite{KW22}.

The simulator \ultsim\ implements the gate rules as written. Every rule of the system acts on one or two wires, and changes only the Pauli boxes on those wires and the scalar. When a gate is applied to all $2n$ rows of a configuration, every row fires a rule of that gate on the same wires. The Pauli boxes of all rows on a wire fit in two vectors of $2n$ bits. The rules of one gate, firing on all rows at once, are therefore a fixed sequence of AND, XOR and NOT operations on $2n/64$ machine words. The $\mathcal{O}(t\cdot n)$ rewrites of a gate sequence take $\mathcal{O}(t\cdot n/64)$ word operations. On circuits without measurements \ultsim\ is up to $9$ times faster than \stim\ for a full configuration, $29$ times for one Pauli string and $332$ times for the $n$ stabilizer generators of a state. With measurements the margin reaches $386$ times on random circuits and $68$ times on the repetition code.

The margins on measurements come from the way the configuration is stored. The configuration of a Clifford $U$ has the rows $UX_iU^\dagger$ and $UZ_iU^\dagger$. We store it column by column: for each wire $q$ the $2n$ bits saying which rows carry an $X$ or $Y$ on $q$, and the $2n$ bits saying which carry a $Z$ or $Y$. Read column-wise, the same bits are the normal forms of the \emph{adjoint} diagrams $U^\dagger Z_qU$ and $U^\dagger X_qU$ (Proposition~\ref{prop:adjoint}). The rules of Section~\ref{sec:measurement} track the scalars of the rows. \ultsim\ keeps the scalars of the adjoint diagrams instead.

With these scalars a deterministic measurement is a read. On the rows the outcome of measuring $Z_a$ needs the sign of a product of up to $n$ rows. On the columns it is the sign of $U^\dagger Z_aU$, the expectation value of $Z_a$ in the state $U\ket{0^n}$ (Lemma~\ref{lem:m1}), and that sign is one stored bit. When the outcome is random, this expectation value is zero. With symbolic outcomes the detector is one stored bit vector, and the expectation of any Pauli observable is read the same way, without measuring it.

A random measurement replaces rows by products of rows. We prove that for the columns this update, the collapse, is the conjugation by one Clifford (Proposition~\ref{prop:collapse}), so every column is updated on its own. The collapses of consecutive measurements are therefore applied to a column in one pass over it, and the configuration is streamed through the cache once per 64 measurements instead of once per measurement. We also show that for one collapse about half of the columns of a scrambled state and nearly all of a sparse one need no pass at all (Lemma~\ref{lem:pivotbits}).

None of this changes the rules. The bits of the configuration after every operation are those of Definition~\ref{def:measrules}, and the scalars of the rows are recovered whenever they are asked for (Section~\ref{sec:forward}).

\paragraph{Contributions.}
(i) The rewrite system of the oriented Heisenberg rules and the proof that it is canonical (Section~\ref{sec:rules}). (ii) The rules for measurement and classically controlled Pauli corrections, with symbolic outcomes and detectors (Section~\ref{sec:measurement}). (iii) The gate rules written as word operations, for one Pauli string and for all rows of a configuration at once (Section~\ref{sec:bits}). (iv) The adjoint-scalar representation of configurations, in which a deterministic measurement is a read and a random one a single pass over the columns (Section~\ref{sec:engine}). (v) An implementation, \ultsim, in C with a Python interface, verified against the definitions of Sections~\ref{sec:rules} and~\ref{sec:measurement}, dense state vectors, \stim\ and Qiskit~\cite{Qiskit24} (Section~\ref{sec:impl}). (vi) Timings against \stim\ and Qiskit on random circuits, single Pauli strings, all $n$ stabilizer generators, the repetition code, and the benchmark circuits of the \stim\ paper, on a laptop and on two servers, with \ultsim\ ahead of \stim\ on every task and at every size, including the sizes where the margins are small (Section~\ref{sec:bench}). (vii) The memory and time of the largest runs: every qubit of a $10^6$-qubit state measured, and a Pauli string propagated through a $10^{11}$-qubit, $2\times10^{12}$-gate circuit (Table~\ref{tab:large} and Section~\ref{sec:resources}).

\paragraph{Relation to \stim.}
\stim\ keeps the inverse tableau, the strings $U^\dagger X_qU$ and $U^\dagger Z_qU$ with their signs, so that a gate is a product of two of them and a deterministic measurement a sign read. That is the common ground. For a random measurement \stim\ transposes the table in place and runs column operations on it~\cite{Gid21}. \ultsim\ never transposes, because the configuration of Section~\ref{sec:measurement} and the inverse tableau are one set of bits, read along rows or along columns (Proposition~\ref{prop:adjoint}). The collapses of up to 64 consecutive measurements are applied in one pass over the columns, and the columns that none of them touches are skipped. This pass is the source of the margins on circuits with measurements, up to $31$ times on a laptop and $386$ times on a server. For many shots of one circuit \stim\ runs a Pauli-frame simulation of the whole circuit per batch of shots. \ultsim\ runs the circuit once with symbolic outcomes, which also gives the detectors, and samples any number of shots from the record of that run.

\section{The rewrite system}\label{sec:rules}

\ultsim\ carries a Pauli string through the gates of a circuit by rewriting one diagram with the rules of Table~\ref{tab:rules}. The rules form a canonical rewrite system, which is proved here: in whatever order they fire, the same Pauli string with the same scalar comes out.

\subsection{Diagrams and notation}\label{sec:notation}

The Pauli matrices are $\eye$, $X$, $Y$ and $Z$, with $X^2=Y^2=Z^2=\eye$ and $XYZ=\imath\eye$. Their $n$-fold tensor products with prefactors $\pm1,\pm\imath$ form the Pauli group $\mathcal{P}_n$, whose elements are the Pauli strings, and $X_j$, $Z_j$ denote $X$ and $Z$ on qubit $j$. The Clifford group is the normalizer of $\mathcal{P}_n$ in the unitary group. Up to global phases it is generated by the Hadamard gate $H=\frac{1}{\sqrt{2}}(X+Z)$, the phase gate $S=\ketbra{0}{0}+\imath\ketbra{1}{1}$ and the controlled-$X$ gate $C(X)=\ketbra{0}{0}\otimes\eye+\ketbra{1}{1}\otimes X$~\cite{stabs,BA04}.

A diagram consists of scalars and of parallel wires, one per qubit, that carry boxes. A Pauli box is one of $X$, $Y$, $Z$ on a wire. A gate box is one of $H$, $S$, $S^\dagger$ on a wire or $C(X)$ on two wires. These are diagrams of the ZX-calculus~\cite{CD,redgreen,Wet20,KW24}. In that calculus $Z$ and $X$ are the $Z$- and $X$-vertices of phase $\pi$, $Y$ abbreviates $\imath XZ$, $S$ is the $Z$-vertex of phase $\pi/2$, and $C(X)$ is a $Z$-vertex joined to an $X$-vertex with the scalar $\sqrt{2}$. The boxes, a scalar, a ket and a bra are drawn as shown below. $S$ and $S^\dagger$ are lettered like $H$, and the dot of $C(X)$ is on its control wire.
\[
  \includegraphics{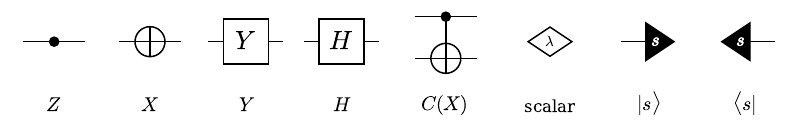}
\]

Diagrams are laid out so that reading left to right reproduces the order of the matrix product. In a diagram denoting $ABC$ the sub-diagram for $A$ stands leftmost and that for $C$ rightmost, so that time flows from right to left and input states appear on the right-hand edge. A diagram for $UQU^\dagger$ thus carries $U$ on the left of $Q$ and $U^\dagger$ on its right. We write $[A]$ for the matrix that a diagram $A$ denotes, its standard interpretation: the product of its scalars times the product of its boxes read left to right.

\subsection{Abstract rewriting}\label{sec:rewriting}

We follow the standard terminology of abstract rewriting~\cite{BN98,Hue80,Der87}. Let $\mathcal{T}$ denote the set of all diagrams (terms) and $\rightarrow$ the one-step rewrite relation on $\mathcal{T}$. We write $\xrightarrow{\star}$ for its reflexive, transitive closure: $A\xrightarrow{\star}B$ holds when there is a finite, possibly empty, chain $A=A_0\rightarrow A_1\rightarrow\cdots\rightarrow A_r=B$. The $\star$-closure of $A$ is $\{A\xrightarrow{\star}\}=\{B\in \mathcal{T} \mid A\xrightarrow{\star}B\}$. Likewise, $\xleftrightarrow{\star}$ denotes the reflexive, transitive and symmetric closure of $\rightarrow$, whose chains may take each step in either direction. A rewrite system is sound if $A\xleftrightarrow{\star}B$ implies $[A]=[B]$. A diagram $D\in \mathcal{T}$ is a normal form if no rule applies to it. We write $A\downarrow$ for a normal form of $A$ when one exists.

The system strongly terminates if there is no infinite rewrite sequence $A_0 \rightarrow A_1 \rightarrow A_2 \rightarrow \cdots$. It is confluent if every divergence can be joined:
\[
B \xleftarrow{\star} A \xrightarrow{\star} C \quad \implies \quad \exists D \in \mathcal{T} \text{ with } B \xrightarrow{\star} D \text{ and } C \xrightarrow{\star} D.
\]
It has unique normal forms if for every $A \in \mathcal{T}$, all normal forms in $\{A\xrightarrow{\star}\}$ are equal. Confluence gives unique normal forms and termination gives their existence, and a system with both properties is called canonical~\cite{BN98,Hul80}. Two lemmas give the criteria we use, one for termination and one for unique normal forms.

\begin{lemma}[Termination measure]\label{lem:measure}
A termination measure for $\rightarrow$ is a map $\mu\colon \mathcal{T} \rightarrow \mathbb{N}$ such that $A \rightarrow B$ implies $\mu(A) > \mu(B)$. If $\rightarrow$ admits a termination measure then it strongly terminates, every rewrite sequence starting at $A$ has at most $\mu(A)$ steps, and every maximal one ends at a normal form.
\end{lemma}
\begin{proof}
A rewrite sequence from $A$ gives a strictly decreasing sequence in $\mathbb{N}$, which therefore has length at most $\mu(A)$. A maximal such sequence ends at a diagram to which no rule applies, that is, at a normal form.
\end{proof}

\begin{lemma}[Semantic uniqueness criterion]\label{lem:semantic}
Let $\rightarrow$ be sound, let $\mathcal{N}\subseteq \mathcal{T}$ be the set of normal forms, and suppose the interpretation $[\,\cdot\,]$ is injective on $\mathcal{N}$. Then $\rightarrow$ has unique normal forms. If in addition $\rightarrow$ strongly terminates, then $\rightarrow$ is confluent.
\end{lemma}
\begin{proof}
Let $D_1, D_2 \in \mathcal{N}$ with $D_1, D_2 \in \{A\xrightarrow{\star}\}$. Soundness gives $[D_1]=[A]=[D_2]$, and injectivity on $\mathcal{N}$ gives $D_1 = D_2$. For confluence, let $B \xleftarrow{\star} A \xrightarrow{\star} C$. By strong termination, $B$ and $C$ each reduce to normal forms, which lie in $\{A\xrightarrow{\star}\}$ and hence are equal by the above. This common normal form joins $B$ and $C$.
\end{proof}

\subsection{Heisenberg diagrams and rules}\label{sec:system}

\begin{definition}[Heisenberg diagrams]\label{def:heisdiag}
A Heisenberg diagram on $n$ qubits is a ZX-diagram consisting of
\begin{enumerate}
  \item[(a)] a finite, non-empty multiset of scalar diamonds with labels in $\{\pm1,\pm\imath\}$, and
  \item[(b)] $n$ parallel wires, each carrying a finite, possibly empty, word in the single-qubit Pauli boxes $X$, $Y$, $Z$ and in the generating Clifford boxes $H$, $S$, $S^\dagger$, $C(X)$ of Section~\ref{sec:notation}. A $C(X)$ box occupies the two wires in its support. The Clifford boxes are partitioned into conjugate pairs. Each pair consists of a box $C\in\{H,S,C(X)\}$ and, to its right on the same wires, a box $C^\dagger$, with $H^\dagger=H$ and $C(X)^\dagger=C(X)$. On each of these wires the boxes strictly between the two are Pauli boxes and complete pairs.
\end{enumerate}
The identity $\eye$ is the bare wire and is never drawn. We write $\mathcal{T}_n^{\mathrm{H}}$ for the set of Heisenberg diagrams on $n$ qubits. For $A \in \mathcal{T}_n^{\mathrm{H}}$ we write $\gamma(A)$ for the number of Clifford gate boxes, that is, twice the number of conjugate pairs, a two-qubit $C(X)$ box counting once. We write $\rho(A)$ for the number of Pauli boxes and $\kappa(A)$ for the number of scalar diamonds.

The initial Heisenberg diagrams are those of the form
\begin{equation}\label{eqn:heisdiag}
  \lambda \cdot C_k \cdots C_1 \, Q \, C_1^\dagger \cdots C_k^\dagger,
\end{equation}
where $Q$ is a tensor product of the single-qubit diagrams $\eye$, $X$, $Y$, $Z$ of Section~\ref{sec:notation} laid out on $n$ parallel wires. Each $C_i$ is one of the generating Clifford diagrams $H$, $S$, $C(X)$ placed on a specified qubit or ordered pair of qubits. The scalar $\lambda \in \{\pm 1, \pm \imath\}$ is drawn as a diamond. For these diagrams $\gamma = 2k$.
\end{definition}

The diagram~\eqref{eqn:heisdiag} denotes $\lambda\,UQU^\dagger$ for $U=C_k\cdots C_1$, where $C_1$ is the first gate in time and, with $C_1^\dagger$, the innermost conjugate pair. Its adjoint diagram $C_1^\dagger\cdots C_k^\dagger\,Q\,C_k\cdots C_1$, the same gates in reverse order, each replaced by its dagger, denotes $U^\dagger QU$. It is again a Heisenberg diagram, that of the circuit $U^\dagger$, once each gate $S^\dagger$ of that circuit is written as three gates $S$, since $S^\dagger=S^3$. The results of this section therefore hold for it too, and the columns that \ultsim\ stores are normal forms of such diagrams (Section~\ref{sec:engine}).

\begin{definition}[Heisenberg rules]\label{def:heisrules}
The Heisenberg rules are the rewrite rules obtained by orienting, from the conjugated form towards the Pauli form, each identity of~\cite{BN23} that conjugates a Pauli string by a generating Clifford gate. The principal rules follow one scheme. For a generating Clifford gate $C$ and a Pauli string $Q$ on the one or two qubits in the support of $C$, the rule indexed by $(C,Q)$ is
\begin{equation}\label{eqn:rulescheme}
  C\, Q\, C^\dagger ~\longrightarrow~ \lambda_{C,Q}\cdot Q',
\end{equation}
where the Pauli string $Q'$ on the support of $C$ and the sign $\lambda_{C,Q}\in\{\pm1\}$ are the unique pair with $C Q C^\dagger = \lambda_{C,Q}\,Q'$. The sign is $-1$ exactly for the four rules H3, PH3, R8 and R11 of Table~\ref{tab:rules}. A rule of the scheme matches only a conjugate pair $C$, $C^\dagger$ of Definition~\ref{def:heisdiag} such that each wire in the support of $C$ carries at most one Pauli box between them. When no wire carries one, the rule is A1. To these we add the auxiliary rules N1--N3 of Table~\ref{tab:rules}, which reduce Pauli boxes on a single wire and fuse scalar diamonds. We write $\rightarrow_{\mathrm{H}}$ for the resulting one-step rewrite relation on $\mathcal{T}_n^{\mathrm{H}}$ and $\mathcal{R}_{\mathrm{H}}$ for the rewrite system $(\mathcal{T}_n^{\mathrm{H}}, \rightarrow_{\mathrm{H}})$.
\end{definition}

The complete rule set is collected in Table~\ref{tab:rules}. For example, rule R8 rewrites the diagram of $C(X)\,(X\otimes Z)\,C(X)$ to that of $-Y\otimes Y$:
\[
  \includegraphics{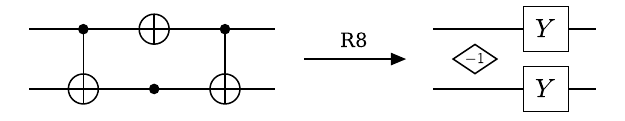}
\]
The rules are those of~\cite{BN23}, oriented and completed with rules A1 and N1 to N3. There each rule is drawn as a diagram, with its derivation, and the phase gate is written $P$, hence the rule names PH1 to PH3. Rule A1 is the oriented form of the identities $H^2=\eye$ and $C(X)^2=\eye$ of~\cite{BN23}, to which we add $SS^\dagger=\eye$. Rules N1 and N2 contain the identities $ZX=\imath Y$, $XZ=-\imath Y$ and $ZZ=\eye$ of~\cite{BN23}, oriented. The scheme \eqref{eqn:rulescheme} gives a rule for every Pauli string on the support of each gate, the identity string included (rule A1), so that no conjugated Pauli string is irreducible.

\begin{table}[tb]
\centering
\caption{The rules of the rewrite system $\mathcal{R}_{\mathrm{H}}$: the rules A1, H1--H3, PH1--PH3 and R1--R15 of the scheme \eqref{eqn:rulescheme}, and the auxiliary rules N1--N3. A rule of $C(X)$ written $Q\rightarrow Q'$ stands for $C(X)\,Q\,C(X)\rightarrow Q'$. The control of $C(X)$ is the first tensor factor.}
\label{tab:rules}
\small
\begin{tabular}{@{}ll@{\hspace{3em}}ll@{\hspace{3em}}ll@{}}
\toprule
\multicolumn{2}{@{}l@{\hspace{3em}}}{rules of $H$ and $S$} & \multicolumn{4}{@{}l@{}}{rules of $C(X)$} \\
\midrule
H1 & $H\,Z\,H \rightarrow X$ & R1 & $X\otimes \eye \rightarrow X\otimes X$ & R9 & $Y\otimes \eye \rightarrow Y\otimes X$ \\
H2 & $H\,X\,H \rightarrow Z$ & R2 & $\eye\otimes X \rightarrow \eye\otimes X$ & R10 & $\eye\otimes Y \rightarrow Z\otimes Y$ \\
H3 & $H\,Y\,H \rightarrow -Y$ & R3 & $X\otimes X \rightarrow X\otimes \eye$ & R11 & $Y\otimes Y \rightarrow -X\otimes Z$ \\
PH1 & $S\,X\,S^\dagger \rightarrow Y$ & R4 & $Z\otimes \eye \rightarrow Z\otimes \eye$ & R12 & $X\otimes Y \rightarrow Y\otimes Z$ \\
PH2 & $S\,Z\,S^\dagger \rightarrow Z$ & R5 & $\eye\otimes Z \rightarrow Z\otimes Z$ & R13 & $Y\otimes X \rightarrow Y\otimes \eye$ \\
PH3 & $S\,Y\,S^\dagger \rightarrow -X$ & R6 & $Z\otimes Z \rightarrow \eye\otimes Z$ & R14 & $Y\otimes Z \rightarrow X\otimes Y$ \\
 &  & R7 & $Z\otimes X \rightarrow Z\otimes X$ & R15 & $Z\otimes Y \rightarrow \eye \otimes Y$ \\
 &  & R8 & $X\otimes Z \rightarrow -Y\otimes Y$ &  &  \\
\midrule
A1 & \multicolumn{5}{l@{}}{$C\, \eye\, C^\dagger \rightarrow \eye$ \quad for $C \in \{H, S, C(X)\}$} \\
N1 & \multicolumn{5}{l@{}}{$Z X \rightarrow \imath\, Y$, \quad $X Z \rightarrow -\imath\, Y$, \quad and cyclic} \\
N2 & \multicolumn{5}{l@{}}{$ZZ \rightarrow \eye$, \quad $XX \rightarrow \eye$, \quad $YY \rightarrow \eye$} \\
N3 & \multicolumn{5}{l@{}}{$\lambda \cdot \lambda' \rightarrow \lambda\lambda'$ \quad (scalar fusion)} \\
\bottomrule
\end{tabular}
\end{table}

\begin{lemma}[Closure]\label{lem:closure}
$\mathcal{T}_n^{\mathrm{H}}$ is closed under $\rightarrow_{\mathrm{H}}$.
\end{lemma}
\begin{proof}
Every rule of Table~\ref{tab:rules} replaces a sub-word on one or two wires by a sub-word on the same wires, and adds, fuses or leaves unchanged a scalar diamond. Both operations preserve the conditions of Definition~\ref{def:heisdiag}. The pairing is also preserved: a rule of the scheme deletes one conjugate pair, and every other Clifford box keeps its partner.
\end{proof}

\subsection{Canonicity}

\begin{proposition}[Strong termination of $\mathcal{R}_{\mathrm{H}}$]\label{prop:strong-termination}
The rewrite system $\mathcal{R}_{\mathrm{H}}$ strongly terminates.
\end{proposition}

\begin{proof}
For a Heisenberg diagram $A$ set
\begin{equation}\label{eqn:measure}
  \mu(A) = 3\,\gamma(A) + 2\,\rho(A) + \kappa(A) ~\in~ \mathbb{N},
\end{equation}
with $\gamma, \rho, \kappa$ as in Definition~\ref{def:heisdiag}.

A rule of the scheme \eqref{eqn:rulescheme}, that is A1, H1--H3, PH1--PH3 or R1--R15, replaces $CQC^\dagger$ by $\lambda_{C,Q}Q'$ and hence lowers $\gamma$ by exactly $2$. It raises $\rho$ by at most $2$, since $Q'$ is supported on the at most two qubits in the support of $C$ and therefore carries at most two non-identity Pauli boxes. It raises $\kappa$ by at most $1$. Hence
\[
  \Delta\mu ~\leq~ -3\cdot 2 + 2\cdot 2 + 1 ~=~ -1 ~<~ 0.
\]
Rule N1 leaves $\gamma$ unchanged, lowers $\rho$ by $1$ as two Pauli boxes are replaced by one, and raises $\kappa$ by $1$, giving $\Delta\mu = -2+1 = -1 < 0$. Rule N2 leaves $\gamma$ and $\kappa$ unchanged and lowers $\rho$ by $2$, giving $\Delta\mu = -4 < 0$. Rule N3 leaves $\gamma$ and $\rho$ unchanged and lowers $\kappa$ by $1$, giving $\Delta\mu = -1 < 0$. In every case $\mu$ strictly decreases, so $\mu$ is a termination measure and Lemma~\ref{lem:measure} applies.
\end{proof}

\begin{proposition}[Characterization of normal forms]\label{prop:normalforms}
A Heisenberg diagram $D \in \mathcal{T}_n^{\mathrm{H}}$ is a normal form for $\mathcal{R}_{\mathrm{H}}$ if and only if $D$ consists of a single scalar $\lambda \in \{\pm 1, \pm \imath\}$ together with a tensor product of $n$ single-qubit diagrams, one per wire. Each of them is $\eye$, $X$, $Y$ or $Z$. The standard interpretation $[\,\cdot\,]$ is injective on the set $\mathcal{N}$ of such diagrams.
\end{proposition}

Its proof is in Appendix~\ref{app:proofs}, with the long proofs of Section~\ref{sec:measurement}.

By Proposition~\ref{prop:normalforms}, the interpretation $[\,\cdot\,]$ identifies $\mathcal{N}$ with $\mathcal{P}_n$. We therefore write a Pauli string, such as the measured observable $Z_a$ or a correction $Q$ in Section~\ref{sec:measurement}, for the diagram in $\mathcal{N}$ that denotes it.

\begin{theorem}[Canonicity of $\mathcal{R}_{\mathrm{H}}$]\label{thm:canonical}
The rewrite system $\mathcal{R}_{\mathrm{H}}$ is strongly terminating and confluent, hence canonical. Every Heisenberg diagram $A$ has a unique normal form $A\!\downarrow \,\in \mathcal{N}$, which is reached by every maximal rewrite sequence starting at $A$.
\end{theorem}

\begin{proof}
Every rule of Table~\ref{tab:rules} is a matrix identity, scalars included, and can be checked directly. Hence $\rightarrow_{\mathrm{H}}$ is sound in the exact sense $[A]=[B]$ required by Lemma~\ref{lem:semantic}. Exactness is needed because injectivity on $\mathcal{N}$ has to distinguish a Pauli string $Q$ from $-Q$ and $\pm\imath Q$, whereas the presentations of~\cite{CD,redgreen,Backens_2014} hold only up to a non-zero scalar factor. The stabilizer calculus is made exact for scalars in~\cite{Bac15}. By Proposition~\ref{prop:normalforms} the interpretation is injective on the set $\mathcal{N}$ of normal forms, and by Proposition~\ref{prop:strong-termination} the system strongly terminates. Lemma~\ref{lem:semantic} therefore applies and gives both unique normal forms and confluence. The system is canonical, and the statement that every maximal rewrite sequence terminates at the unique normal form is Lemma~\ref{lem:measure} together with uniqueness.
\end{proof}

A syntactic proof through local confluence of critical pairs and Newman's lemma~\cite{BN98} is also possible, in the double-pushout framework for rewriting string diagrams~\cite{Bon+22,Bon+22b,Bon+22c}.

\subsection{Number of rewrites}\label{sec:bound}

In the bounds of this section and the next, $t$ counts gates drawn from the three generators $\{H,S,C(X)\}$ to which Table~\ref{tab:rules} applies. For these bounds a circuit over a larger gate set is first written with these three, which changes $t$ by at most a constant factor: $Z=S^2$, $X=HS^2H$, $Y=\imath XZ$, $S^\dagger=S^3$, $C(Z)=(\eye\otimes H)\,C(X)\,(\eye\otimes H)$, and $\mathrm{SWAP}$ is three $C(X)$ gates.

\begin{proposition}[Graphical rewrite upper bound]\label{prop:upper-bound}
Let $U$ be a Clifford circuit on $n$ qubits consisting of $t$ gates. For any Pauli string $Q \in \mathcal{P}_n$, the Heisenberg diagram representing $UQU^\dagger$ reduces to its normal form in at most $2t$ rewrite steps. Rewriting the diagrams of the $2n$ generators $X_1,\dots,X_n,Z_1,\dots,Z_n$ of $\mathcal{P}_n$ therefore takes at most $4\,t\,n = \mathcal{O}(t\cdot n)$ rewrite steps.
\end{proposition}

\begin{proof}
Fix a Pauli string $Q$ and consider the diagram \eqref{eqn:heisdiag} with $k=t$. Each rule of the scheme \eqref{eqn:rulescheme} removes one conjugate pair, and there are $t$ pairs, so exactly $t$ such steps occur.

The auxiliary rules N1 and N2 never fire during this process. The initial diagram carries at most one Pauli box per wire. Every rule of the scheme \eqref{eqn:rulescheme} replaces the Pauli boxes on the one or two wires in the support of $C$ by the boxes of $Q'$, which again carries at most one box per wire. The invariant is therefore preserved. Only N3 is needed, to fuse the at most $t$ scalars produced, which takes at most $t$ further steps. The total is at most $2t$.

Running the above for each of the $2n$ generators $X_1,\dots,X_n,Z_1,\dots,Z_n$ gives at most $2n\cdot 2t = 4tn$ steps. The count holds for every rewrite sequence.
\end{proof}

\section{Measurement}\label{sec:measurement}

The rewrite system $\mathcal{R}_{\mathrm{H}}$ of Section~\ref{sec:rules} covers circuits of Clifford gates. Stabilizer circuits also contain computational-basis measurements and classical control conditioned on their outcomes. A gate conjugates the generators of a stabilizer group, and a measurement replaces at most one of them. With the rules of this section the system covers a whole stabilizer circuit, and \ultsim\ runs them in the form given in Section~\ref{sec:engine}. The proofs that are not given in this section are in Appendix~\ref{app:proofs}.

\subsection{Stabilizer configurations}

Measurement acts on a set of generators rather than on a single conjugated Pauli string, so we extend the rewrite system from single diagrams to lists of diagrams.

\begin{definition}[Stabilizer configuration]\label{def:config}
A stabilizer configuration on $n$ qubits is an ordered list
\[
  \mathcal{D} = \left(D^{x}_1, \dots, D^{x}_n\,;\, D^{z}_1, \dots, D^{z}_n\right)
\]
of $2n$ Heisenberg diagrams, its rows. It is reduced if every row lies in $\mathcal{N}$. A reduced configuration is proper if every row has scalar $\pm1$, so that it denotes a Hermitian operator, and if
\[
  \varepsilon(D^{z}_i, D^{z}_j) = \varepsilon(D^{x}_i, D^{x}_j) = 0 \quad\text{and}\quad \varepsilon(D^{x}_i, D^{z}_j)=\delta_{ij}
  \qquad \text{for all } i,j.
\]
Here $\varepsilon(D,D')\in\{0,1\}$ is the commutation index of Definition~\ref{def:commindex}, which is $0$ when the two rows commute and $1$ when they anticommute. A configuration with a gate box in some row is reduced row by row with the rules of Table~\ref{tab:rules}, and by Theorem~\ref{thm:canonical} the result is unique. We call $D^{z}_1,\dots,D^{z}_n$ the stabilizer rows and $D^{x}_1,\dots,D^{x}_n$ the destabilizer rows, following the terminology of~\cite{AD04}. The configuration represents the state stabilized by $\langle [D^z_1],\dots,[D^z_n]\rangle$. The initial configuration $\mathcal{D}_0$, representing $\ket{0^n}$, has $D^{z}_i = Z_i$ and $D^{x}_i = X_i$.
\end{definition}

In a proper configuration the rows are Hermitian and form a symplectic basis of $\mathcal{P}_n$ modulo phases. The measurement rules below rely on properness, and Proposition~\ref{prop:proper} shows that every rule preserves it. Stabilizers transform covariantly: if $Q$ stabilizes $\ket{\psi}$ then $UQU^\dagger$ stabilizes $U\ket{\psi}$, since $UQU^\dagger\,U\ket{\psi}=UQ\ket{\psi}=U\ket{\psi}$. If the rows $D$ represent $\ket{\psi}$, the rows $C\,D\,C^\dagger$ therefore represent $C\ket{\psi}$.

\subsection{Products and commutation tests}

The measurement rules require multiplying two rows and testing whether two rows commute. Both operations are carried out by the auxiliary rules N1--N3 of Table~\ref{tab:rules}.

\begin{definition}[Product rule M0]\label{def:M0}
Given normal forms $D, D' \in \mathcal{N}$, let $D\cdot D'$ be the diagram obtained by placing $D'$ to the right of $D$ on the same $n$ wires. It is a Heisenberg diagram, with $\gamma=0$, $\kappa=2$ and at most two Pauli boxes per wire. Rule M0 stands for a maximal sequence of applications of N1--N3 to $D\cdot D'$.
\end{definition}

\begin{lemma}[Correctness and cost of M0]\label{lem:M0}
Let $D, D' \in \mathcal{N}$. The diagram $D\cdot D'$ has a unique normal form, denoted $D \odot D' \in \mathcal{N}$, it satisfies $[D\odot D'] = [D][D']$, and it is reached in at most $2n+1$ rewrite steps.
\end{lemma}

\begin{proof}
Uniqueness and existence of the normal form are Theorem~\ref{thm:canonical}, and $[D\odot D']=[D][D']$ follows from soundness. For the bound, each of the $n$ wires carries at most two Pauli boxes. At most one application of N1 or N2 per wire therefore reduces it to at most one box, giving at most $n$ steps. These produce at most $n$ scalars, which together with the two scalars of $D$ and $D'$ are fused by at most $n+1$ applications of N3. The total is at most $2n+1$.
\end{proof}

\begin{definition}[Commutation index]\label{def:commindex}
For $D, D' \in \mathcal{N}$ let $\varepsilon(D,D') \in \{0,1\}$ be the parity of the number of wires on which $D$ and $D'$ carry distinct non-identity Pauli boxes. It does not depend on the scalars of $D$ and $D'$, and on their boxes it is the symplectic form on Pauli strings.
\end{definition}

\begin{lemma}[Graphical commutation test]\label{lem:commtest}
For $D,D'\in\mathcal{N}$ we have
\[
  [D][D'] = (-1)^{\varepsilon(D,D')}[D'][D],
\]
so $[D]$ and $[D']$ commute if and only if $\varepsilon(D,D')=0$. The index $\varepsilon(D,D')$ is computed graphically as the parity of the number of wires on which rule N1 fires in the reduction of $D\cdot D'$ and is therefore obtained in at most $n$ rewrite steps.
\end{lemma}

\begin{proof}
On a single wire, two Pauli boxes commute unless they are distinct and both non-identity, in which case they anticommute. Tensor factors multiply, so the total sign picked up in exchanging $[D]$ and $[D']$ is $(-1)^c$ with $c$ the number of wires carrying distinct non-identity boxes, that is $(-1)^{\varepsilon(D,D')}$. In the reduction of $D\cdot D'$, rule N2 fires on a wire exactly when the two boxes are equal and non-identity. Rule N1 fires exactly when they are distinct and both non-identity, and no rule fires when at least one is the identity. Hence the wires on which N1 fires are those counted by $\varepsilon$. Only the $n$ steps on single wires are needed, since the scalar fusions do not enter the count.
\end{proof}

For example, take $D = Z\otimes X\otimes \eye$ and $D' = Z\otimes Z\otimes X$ on three wires, placed side by side and reduced wire by wire:
\begin{equation}\label{eqn:M0example}
    \includegraphics{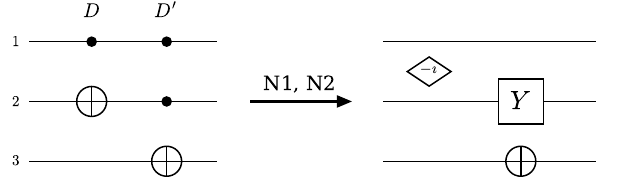}
\end{equation}
On wire $1$ both boxes are $Z$ and rule N2 deletes them. On wire $2$ the boxes are distinct and non-identity, so rule N1 fires and contributes the scalar $-\imath$ together with a $Y$. On wire $3$ one box is the identity and no rule fires. Hence $D \odot D' = -\imath\,(\eye\otimes Y\otimes X)$, and since N1 fired on exactly one wire, Lemma~\ref{lem:commtest} gives $\varepsilon(D,D')=1$: the two strings anticommute.

\subsection{Measurement rules}

Measuring qubit $a$ in the computational basis with outcome $s\in\{0,1\}$ applies the projector $\Pi^{(s)}_a = \frac{1}{2}(\eye + (-1)^s Z_a)$. In the notation of Section~\ref{sec:notation} the projector is the bra $\bra{s}$ followed by the ket $\ket{s}$, so that the measured wire is cut:
\begin{equation}\label{eqn:projector}
    \vcenter{\hbox{\includegraphics{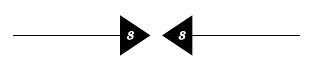}}}~~=~~\ketbra{s}{s}_a\,,
\end{equation}
and the measured observable is the Pauli string $Z_a \in \mathcal{N}$, drawn as a single filled dot on wire $a$.

\begin{definition}[Gate application and measurement rules M1--M3]\label{def:measrules}
Rule G (gate application). Given a generating Clifford $C$, replace every row $D$ of the configuration by the Heisenberg diagram $C\,D\,C^\dagger$.

Rules M1--M3 below are applicable only to reduced configurations, since $\varepsilon$ and $\odot$ are defined only on $\mathcal{N}$. Their commutation tests and products act on copies of the rows, because reducing $D\cdot D'$ consumes both factors. Copying a row is part of these rules, not a rewrite, and costs $\mathcal{O}(n)$ operations. For a measurement of qubit $a$, let $\mathcal{D}$ be a proper configuration. Let $\mathcal{A}$ be the set of stabilizer rows that anticommute with $Z_a$ and $\mathcal{B}$ the set of destabilizer rows that do, that is $\mathcal{A} = \{i : \varepsilon(D^{z}_i, Z_a)=1\}$ and $\mathcal{B}=\{i : \varepsilon(D^{x}_i, Z_a)=1\}$.

Rule M1 (deterministic case), applicable when $\mathcal{A}=\emptyset$. Let
\[
  E ~=~ \bigodot_{i \in \mathcal{B}} D^{z}_i ~\in~ \mathcal{N}
\]
be formed by repeated application of M0 in order of increasing index. Then $E = \pm Z_a$, the outcome is the $s\in\{0,1\}$ with $E = (-1)^s Z_a$, and $\mathcal{D}$ is left unchanged.

Rule M2 (random case), applicable when $\mathcal{A}\neq\emptyset$. Let $p = \min \mathcal{A}$ be the pivot and let $\Gamma = D^{z}_p$ be the pivot row. Then
\begin{enumerate}
  \item[1.] For every $i \in \mathcal{A}\setminus\{p\}$, replace $D^{z}_i$ by $\Gamma \odot D^{z}_i$.
  \item[2.] For every $j \in \mathcal{B}$, replace $D^{x}_j$ by $\Gamma \odot D^{x}_j$.
  \item[3.] Replace $D^{x}_p$ by $\Gamma$, and replace $D^{z}_p$ by $(-1)^s Z_a$, where $s\in\{0,1\}$ is the outcome.
\end{enumerate}
The outcome $s$ is uniformly distributed on $\{0,1\}$.

Rule M3 (classical control). A Pauli correction $Q\in\mathcal{P}_n$ conditioned on the outcome of the $k$-th measurement of the circuit is applied when that outcome is $1$. It replaces each row $D$ by $Q\odot D \odot Q^{\dagger}$, which by Lemma~\ref{lem:commtest} equals $(-1)^{\varepsilon(Q,D)}D$.
\end{definition}

Rule M3 conjugates a row by a Pauli string. This leaves every box where it stands and introduces the scalar $-1$ when the two anticommute:
\begin{equation}\label{eqn:M3diagram}
    \includegraphics{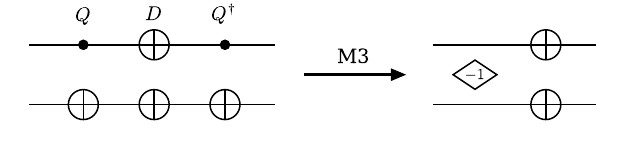}
\end{equation}
Here $Q = Z\otimes X$ and $D = X\otimes X$ carry distinct non-identity boxes on wire $1$ alone, so $\varepsilon(Q,D)=1$ and the correction contributes the scalar $-1$.

\begin{example}[Measuring both halves of a Bell pair]\label{ex:bellmeas}
Take $n=2$ and the circuit that prepares $\ket{\phi^+}=(\ket{00}+\ket{11})/\sqrt{2}$ by a Hadamard on qubit $1$ followed by $C(X)$ from qubit $1$ to qubit $2$, and then measures qubits $1$ and $2$ in turn. Starting from
\[
  \mathcal{D}_0 = \left(\,X\otimes\eye,~ \eye\otimes X ~;~ Z\otimes\eye,~ \eye\otimes Z\,\right),
\]
rule G inserts each gate into every row, and the rules of Table~\ref{tab:rules} named on the arrows remove it. The $2n$ rows are written one above the other, the gray line separating the destabilizer half from the stabilizer half:
\begin{equation}\label{eqn:bellprep}
    \includegraphics[width=\textwidth]{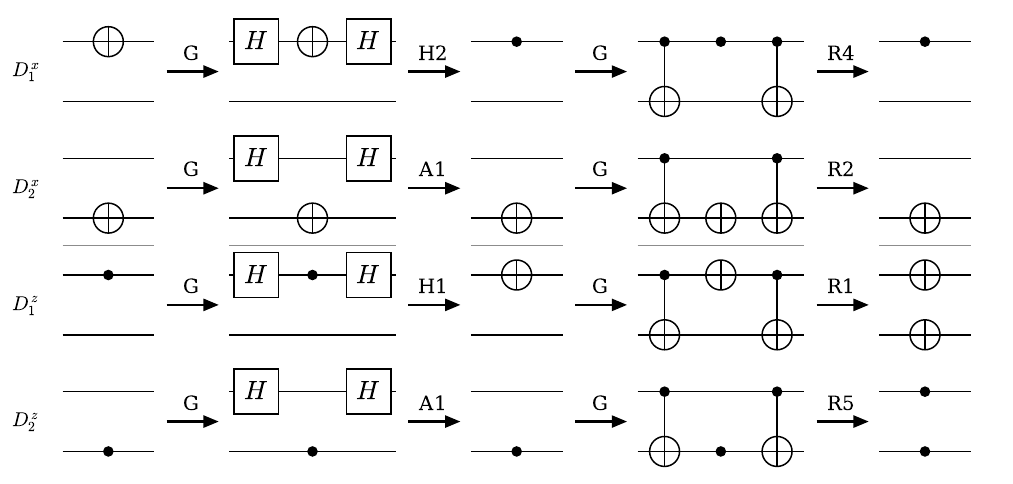}
\end{equation}
This gives the proper configuration
\[
  \mathcal{D} = \left(\,Z\otimes\eye,~ \eye\otimes X ~;~ X\otimes X,~ Z\otimes Z\,\right),
\]
whose stabilizer rows generate the stabilizer group $\{\eye, X\otimes X, -Y\otimes Y, Z\otimes Z\}$ of $\ket{\phi^+}$. Measuring qubit $1$ means testing the rows against $Z_a = Z\otimes\eye$. By Lemma~\ref{lem:commtest}, $\varepsilon(X\otimes X, Z\otimes\eye)=1$ since the two diagrams carry distinct non-identity boxes on wire $1$ only, while $\varepsilon(Z\otimes Z, Z\otimes \eye)=0$. Hence $\mathcal{A}=\{1\}$, and rule M2 applies with pivot $p=1$ and $\Gamma = X\otimes X$. No other row anticommutes with $Z\otimes\eye$, so steps 1 and 2 change nothing, and step 3 gives
\[
  \mathcal{D}' = \left(\,X\otimes X,~ \eye\otimes X ~;~ (-1)^s\, Z\otimes\eye,~ Z\otimes Z\,\right),
\]
or, graphically, with the pivot row labeled,
\begin{equation}\label{eqn:M2diagram}
    \includegraphics{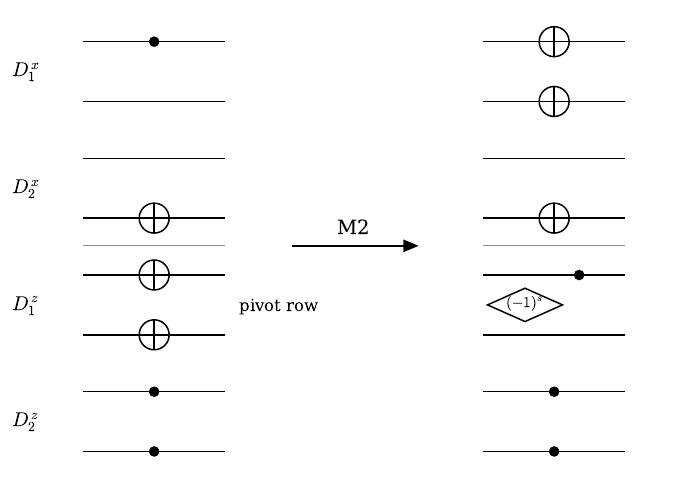}
\end{equation}
The stabilizer rows of $\mathcal{D}'$ generate $\langle (-1)^s Z\otimes \eye,\ Z\otimes Z\rangle$, which stabilizes $\ket{00}$ for $s=0$ and $\ket{11}$ for $s=1$, each with probability $\frac{1}{2}$.

For the second qubit, against $Z_a = \eye\otimes Z$ we find $\varepsilon((-1)^sZ\otimes\eye, \eye\otimes Z)=0$ and $\varepsilon(Z\otimes Z, \eye\otimes Z)=0$, so $\mathcal{A}=\emptyset$ and rule M1 applies. Both destabilizer rows of $\mathcal{D}'$ anticommute with $\eye \otimes Z$, since $X\otimes X$ and $\eye\otimes X$ each carry a box distinct from $Z$ on wire $2$, so $\mathcal{B}=\{1,2\}$ and
\[
  E ~=~ D^{z}_1 \odot D^{z}_2 ~=~ \left((-1)^s Z\otimes\eye\right)\odot\left(Z\otimes Z\right) ~=~ (-1)^s\,\eye\otimes Z,
\]
or, graphically,
\begin{equation}\label{eqn:M1diagram}
    \includegraphics{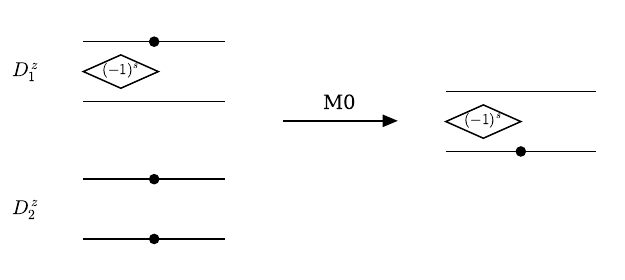}
\end{equation}
where the dots on wire $1$ cancel by N2 and a single dot remains on wire $2$. The outcome is therefore $s$ with certainty and no row changes: the second half of the Bell pair gives the same outcome as the first.
\end{example}

\begin{proposition}[Correctness of M1 and M2]\label{prop:meas-correct}
Let $\mathcal{D}$ be a proper configuration representing the stabilizer state $\ket{\psi}$, and let qubit $a$ be measured in the computational basis.
\begin{enumerate}
  \item[(i)] If $\mathcal{A}=\emptyset$ then the outcome is deterministic, rule M1 computes it, and the post-measurement state is $\ket{\psi}$.
  \item[(ii)] If $\mathcal{A}\neq\emptyset$ then each outcome occurs with probability $\frac{1}{2}$, and rule M2 produces a proper configuration representing the post-measurement state $\Pi^{(s)}_a\ket{\psi}$, normalized.
\end{enumerate}
\end{proposition}

\begin{proposition}[Preservation of properness]\label{prop:proper}
Proper configurations are mapped to proper configurations by rule G followed by row-wise reduction by the rules of Table~\ref{tab:rules}, and by each of the rules M1--M3 of Definition~\ref{def:measrules}.
\end{proposition}

\begin{proof}
For rule G, each $[D]$ is replaced by $[C][D][C]^\dagger$, and conjugation by a fixed unitary preserves Hermiticity, commutation and anticommutation, hence every value $\varepsilon(D,D')$. The rules of Table~\ref{tab:rules} preserve $[D]$ exactly, by soundness, and by Lemma~\ref{lem:commtest} the index $\varepsilon$ depends only on $[D]$ and $[D']$, so they preserve properness as well. Applying them row by row makes the configuration reduced again after an application of G. For M1 nothing changes. For M2, properness of the output is shown in the proof of Proposition~\ref{prop:meas-correct}(ii) in Appendix~\ref{app:proofs}. For M3, each row is multiplied by $\pm1$, which affects neither Hermiticity nor $\varepsilon$.
\end{proof}

\subsection{Confluence with measurement}

Measurement is non-deterministic, so the confluence statement below is stated for a fixed outcome string.

\begin{proposition}[Confluence of the extended system]\label{prop:meas-confluence}
Let $\mathcal{R}_{\mathrm{H}}^{\mathrm{M}}$ act on states $(\mathcal{D},w)$, where $\mathcal{D}$ is a stabilizer configuration that is proper once its rows are reduced and $w$ is the remaining part of the circuit. The circuit $w$ is a word over generating Clifford gates, measurements $\mathrm{meas}_a$ of a qubit $a$ in the computational basis and classically controlled Pauli corrections $\mathrm{corr}_{Q,k}$, each applying $Q$ when the outcome of the $k$-th measurement is $1$. The rules of $\mathcal{R}_{\mathrm{H}}^{\mathrm{M}}$ are
\begin{enumerate}\item[(R)] Any rule of Table~\ref{tab:rules} applied to one row, leaving $w$ fixed.\item[(G)] If $w = C\,w'$ and $\mathcal{D}$ is reduced, apply rule G of Definition~\ref{def:measrules} with $C$ and continue with $w'$.\item[(M)] If $w = \mathrm{meas}_a\,w'$ and $\mathcal{D}$ is reduced, apply M1 or M2 as Definition~\ref{def:measrules} says and continue with $w'$.\item[(P)] If $w = \mathrm{corr}_{Q,k}\,w'$ and $\mathcal{D}$ is reduced, apply M3 with $Q$ and $k$ and continue with $w'$.\end{enumerate}
Fix an outcome string $s \in \{0,1\}^m$ for the $m$ measurements of $w$. Then $\mathcal{R}_{\mathrm{H}}^{\mathrm{M}}$ is strongly terminating and confluent on that branch: the final state is uniquely determined and is reached by every maximal rewrite sequence compatible with $s$.
\end{proposition}

\begin{remark}[On the pivot]\label{remark:pivot}
Proposition~\ref{prop:meas-confluence} needs the pivot to be fixed. Another choice of $p \in \mathcal{A}$ gives stabilizer rows that generate the same group, so without the rule $p=\min\mathcal{A}$ the final configuration would be unique only up to a change of generating set.
\end{remark}

\subsection{Number of rewrites with measurement}

The count of Proposition~\ref{prop:upper-bound} extends to a whole stabilizer circuit.

\begin{theorem}[Graphical Gottesman--Knill theorem]\label{theorem:gk}
Let $w$ be a circuit on $n$ qubits consisting of $t$ Clifford gates drawn from $\{H,S,C(X)\}$, $m$ computational-basis measurements, and at most one classically controlled Pauli correction per measurement, applied to the initial state $\ket{0^n}$. Then $w$ is simulated by the rewrite system $\mathcal{R}_{\mathrm{H}}^{\mathrm{M}}$, starting from the configuration $\mathcal{D}_0$, in
\[
  \mathcal{O}\!\left(t\cdot n ~+~ m\cdot n^2\right)
\]
graphical rewrites in total. The measurement outcomes so produced are distributed exactly as those of $w$. The circuit $w$ is therefore classically simulable in polynomial time, which is the Gottesman--Knill theorem~\cite{stabs,AD04}.
\end{theorem}

\begin{remark}
The bound of Theorem~\ref{theorem:gk} matches the tableau algorithm of~\cite{AD04}, which costs $\mathcal{O}(n)$ per unitary gate and $\mathcal{O}(n^2)$ per measurement. The destabilizer rows of Definition~\ref{def:config} are what~\cite{AD04} uses to avoid the Gaussian elimination that costs $\mathcal{O}(n^3)$ in the deterministic case, and rule M1 inherits that saving. The preprint~\cite{BN23} treats circuits without measurement.
\end{remark}

\subsection{Symbolic outcomes and detectors}\label{sec:symbolic}

To find the detectors of a circuit, the parities of outcomes that are fixed in the absence of noise, all its outcome branches have to be treated together. Only the scalar diamonds of a configuration depend on the outcomes, never its Pauli boxes. The outcomes can therefore be kept as symbols, and all branches of a circuit rewritten at once.

\begin{definition}[Symbolic outcomes]\label{def:symbolic}
Number the measurements of the circuit $w$ as $1,\dots,m$ in the order in which they occur, and attach to the $j$-th an outcome symbol $s_j$ ranging over $\mathbb{F}_2$. A symbolic scalar is an expression $\lambda\,(-1)^{\tau}$ with $\lambda\in\{\pm1,\pm\imath\}$ and $\tau=\bigoplus_{k\in K}s_k$ a parity of outcome symbols, $K\subseteq\{1,\dots,m\}$, where $\oplus$ is addition modulo $2$ throughout. Symbolic scalars form an abelian group under multiplication. Scalar diamonds may carry them, and rule N3 multiplies their labels in this group. The rows of a proper configuration then carry scalars $\pm(-1)^{\tau}$. The symbolic rules act on triples $(\mathcal{D},w,L)$, where $(\mathcal{D},w)$ is a state as in Proposition~\ref{prop:meas-confluence} and $L$ is the list of detectors recorded so far, initially empty. They are those of Definition~\ref{def:measrules} with the following changes, where $j$ is the number of the measurement being performed and $a$ its qubit.
\begin{enumerate}
  \item[(M1)] The product $E$ now carries a symbolic scalar, $E=(-1)^{c_j\oplus\tau_j}Z_a$ with $c_j\in\{0,1\}$. The rule appends the detector $s_j\oplus\tau_j=c_j$ to $L$. Every later correction conditioned on measurement $j$ then uses $c_j\oplus\tau_j$ in place of $s_j$.
  \item[(M2)] Step 3 replaces $D^{z}_p$ by $(-1)^{s_j}Z_a$.
  \item[(M3)] A correction $Q$ conditioned on the outcome of measurement $k$ replaces each row $D$ by $(-1)^{s_k\,\varepsilon(Q,D)}D$.
\end{enumerate}
\end{definition}

\begin{proposition}[Canonicity with symbolic outcomes]\label{prop:symbolic}
With the symbolic rules in place of M1--M3, the system $\mathcal{R}_{\mathrm{H}}^{\mathrm{M}}$ of Proposition~\ref{prop:meas-confluence}, acting on triples $(\mathcal{D},w,L)$, is strongly terminating and confluent without fixing the outcomes. It satisfies the rewrite bound of Theorem~\ref{theorem:gk}. The final configuration and the final list $L$ of detectors are uniquely determined. Assign values to the outcome symbols of the measurements treated by M2 and give the others the values of their detectors. Substituting these values into the final configuration gives the final configuration of Proposition~\ref{prop:meas-confluence} on the branch with these outcomes, and every branch arises in this way.
\end{proposition}

\begin{corollary}[Detectors]\label{cor:detectors}
Let $m_{\mathrm{det}}$ be the number of measurements treated by M1. The detectors $s_j\oplus\tau_j=c_j$ in the final list $L$ hold for every outcome string the circuit can produce, and they form a basis of all such relations. Every equation $\bigoplus_{k\in K}s_k=c$ that holds for all outcome strings of the circuit is a sum of detectors in $L$. A complete set of $m_{\mathrm{det}}$ independent detectors is obtained in $\mathcal{O}(t\cdot n+m\cdot n^2)$ rewrites, for all $2^{m-m_{\mathrm{det}}}$ branches at once.
\end{corollary}

\begin{example}[Repeated parity measurement]\label{ex:detector}
Take data qubits $1,2$ prepared in $\ket{+}\ket{+}$ by Hadamard gates and ancillas $3,4$ in $\ket{0}$, and measure $Z_1Z_2$ twice. The first measurement is a $C(X)$ from each of the qubits $1$ and $2$ to qubit $3$, followed by the measurement of qubit $3$. The second is the same with qubit $4$ in place of qubit $3$. With time running from right to left, the circuit is
\begin{equation}\label{eqn:paritycircuit}
    \includegraphics{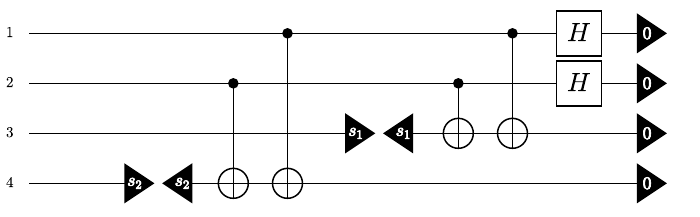}
\end{equation}
Writing $Z_1Z_2Z_3$ for the Pauli-string diagram $Z\otimes Z\otimes Z\otimes\eye$, and similarly for the other rows, the configuration before the first measurement is
\[
\mathcal{D}=\left(Z_1,\ Z_2,\ X_3,\ X_4\,;\ X_1X_3,\ X_2X_3,\ Z_1Z_2Z_3,\ Z_4\right).
\]
The first two stabilizer rows anticommute with $Z_3$, so the measurement is random, with pivot row $\Gamma=X_1X_3$, and the symbolic rule M2 gives
\[
\mathcal{D}'=\left(X_1X_3,\ Z_2,\ X_1,\ X_4\,;\ (-1)^{s_1}Z_3,\ X_1X_2,\ Z_1Z_2Z_3,\ Z_4\right).
\]
The second pair of $C(X)$ gates is then applied by rule G and removed by the rules of Table~\ref{tab:rules}. The stabilizer rows are then $(-1)^{s_1}Z_3$, $X_1X_2$, $Z_1Z_2Z_3$ and $Z_1Z_2Z_4$, none of which anticommutes with $Z_4$, so the second measurement is deterministic. The destabilizer rows are $X_1X_3X_4$, $Z_2$, $X_1X_4$ and $X_4$, so $\mathcal{B}=\{1,3,4\}$ and M1 forms
\[
E=(-1)^{s_1}Z_3\odot Z_1Z_2Z_3\odot Z_1Z_2Z_4=(-1)^{s_1}Z_4 ,
\]
appending the detector $s_2\oplus s_1=0$ to $L$: the two measurements of $Z_1Z_2$ agree, although each outcome alone is random. This is the detector that compares consecutive rounds of a syndrome-extraction circuit, obtained here for both values of $s_1$ at once. Applied to Example~\ref{ex:bellmeas}, the same rule appends the detector $s_2\oplus s_1=0$ for the two halves of a Bell pair.
\end{example}

\begin{remark}[Detectors and ZX approaches to fault tolerance]
Detectors are the objects on which circuit-level simulation and decoding of error-correcting codes operate~\cite{Gid21}. The part of a circuit in which errors trigger a given detector is its detecting region~\cite{MBG23}, described in the ZX-calculus by the Pauli webs of Bombin et al.~\cite{Bom+24}. ZX rewrites that preserve fault-tolerance properties are developed in~\cite{RPK25,RPK26,RKR25}. The detectors of Corollary~\ref{cor:detectors} are the parity checks of the outcome code of Delfosse and Paetznick~\cite{DP23}, who show that the possible outcome strings of a Clifford circuit form a code. Rather than transforming a circuit while preserving its fault-tolerance properties, Corollary~\ref{cor:detectors} computes a complete set of independent detectors of a fixed circuit by canonical rewriting, for all outcomes at once. Recovering the Pauli web of each detector as well would connect the two approaches.
\end{remark}

\section{Rewriting as bit arithmetic}\label{sec:bits}

\ultsim\ runs the gate rules of Section~\ref{sec:rules} as they are written. Here they become operations on machine words, first for one Pauli string and then for all rows of a configuration at once.

\subsection{Encoding}
A Pauli box is encoded by its symplectic bits, $\eye=(0,0)$, $X=(1,0)$, $Z=(0,1)$, $Y=(1,1)$, and a Pauli string by the two bit vectors $x,z\in\mathbb{F}_2^n$ together with the exponent $k\in\mathbb{Z}_4$ of its scalar $\lambda=\imath^k$. The Hermitian string with bits $(x,z)$ is $\imath^{\,x\cdot z}X^xZ^z$, the tensor product of the single-wire boxes, with $x\cdot z$ the number of wires where both bits are $1$, that is the number of $Y$ boxes. On one wire, rules N1--N3 then become a lookup table: the product of the boxes with bits $\alpha$ and $\beta$ is $\imath^{k}$ times the box with bits $\alpha\oplus\beta$, with $k=1$ for the cyclic order $(X,Y),(Y,Z),(Z,X)$, $k=3$ for the reverse order, and $k=0$ otherwise. The commutation index of two strings with bits $(x,z)$ and $(x',z')$ is $\varepsilon(D,D')=\sum_q (x_qz'_q\oplus z_qx'_q)\bmod 2$.

\subsection{One Pauli string}\label{sec:single}
For one Pauli string $Q$ and a circuit of $t$ gates, the rewriting of $C_t\cdots C_1QC_1^\dagger\cdots C_t^\dagger$ removes the innermost pair first. Removing the pair of a one-qubit gate changes the box on its wire and possibly the scalar (rules H1--H3, PH1--PH3). Removing a $C(X)$ pair changes the two boxes on its wires and possibly the scalar (R1--R15). Nothing else in the diagram is touched. The rewriting is therefore a loop over the gates in time order with a table lookup per gate, $\mathcal{O}(1)$ per conjugate pair and at most $2t$ rewrites in all. Proposition~\ref{prop:upper-bound} guarantees this count for any order. In \ultsim\ the lookup table is generated from Table~\ref{tab:rules}, so the rules are written down in one place only. Rewriting the adjoint diagram $U^\dagger QU$ is the same loop with the gates in reverse order, each replaced by its dagger.

\subsection{All rows at once}\label{sec:rows}
For a configuration, rule G puts the same gate on the same wires of all $2n$ rows, and every row fires the rule of the scheme for the boxes it carries there. With the rows stored column-wise, the $2n$ $x$-bits of wire $q$ in a vector $\mathbf{x}_q$ of $2n/64$ words and the $z$-bits in $\mathbf{z}_q$, rule G becomes a map on bit vectors. Write $\mathbf{s}$ for the vector of sign bits of the rows (the rows of a proper configuration are Hermitian, so their scalars are $\pm1$). The vectors are over $\mathbb{F}_2$, $\oplus$ and products act bitwise, $\mathbf{1}$ is the all-ones vector, and $u\mapsto v$ means that rule G replaces $u$ by $v$:
\begin{align*}
H_a&:\quad (\mathbf{x}_a,\mathbf{z}_a,\mathbf{s})\mapsto(\mathbf{z}_a,\ \mathbf{x}_a,\ \mathbf{s}\oplus\mathbf{x}_a\mathbf{z}_a),\\
S_a&:\quad (\mathbf{x}_a,\mathbf{z}_a,\mathbf{s})\mapsto(\mathbf{x}_a,\ \mathbf{x}_a\oplus\mathbf{z}_a,\ \mathbf{s}\oplus\mathbf{x}_a\mathbf{z}_a),\\
C(X)_{c\to t}&:\quad (\mathbf{x}_c,\mathbf{z}_c,\mathbf{x}_t,\mathbf{z}_t,\mathbf{s})\mapsto(\mathbf{x}_c,\ \mathbf{z}_c\oplus\mathbf{z}_t,\ \mathbf{x}_c\oplus\mathbf{x}_t,\ \mathbf{z}_t,\ \mathbf{s}\oplus\mathbf{x}_c\mathbf{z}_t(\mathbf{x}_t\oplus\mathbf{z}_c\oplus\mathbf{1})).
\end{align*}
Each line is Table~\ref{tab:rules} read off bit by bit. The scalar $-1$ of H3 and PH3 appears where a row has $Y$ on the wire. That of R8 and R11 appears where the boxes on control and target are $X\otimes Z$ or $Y\otimes Y$. In the last line, $\mathbf{x}_c\mathbf{z}_t$ marks the four pairs with $X$ or $Y$ on the control and $Z$ or $Y$ on the target, and the factor $\mathbf{x}_t\oplus\mathbf{z}_c\oplus\mathbf{1}$ keeps these two. The three lines are the Aaronson--Gottesman tableau updates~\cite{AD04} with the roles of rows and columns exchanged, and they are the whole of rule G for a gate: $\mathcal{O}(n/64)$ word operations.

The same layout serves any set of rows, not only configurations. The $n$ stabilizer generators $UZ_jU^\dagger$ of a state~\cite{stabs} are obtained by rewriting the $n$ rows $Z_1,\dots,Z_n$ at once, in $\mathcal{O}(t\cdot n/64)$ word operations, a task that Section~\ref{sec:bench} times.

\section{The adjoint-scalar representation}\label{sec:engine}

The measurement rules of Section~\ref{sec:measurement} work by multiplying rows. \ultsim\ reaches the same bits without multiplying rows: it reads the configuration by columns, which are also normal forms of diagrams, and keeps their scalars instead of those of the rows. We call this the adjoint-scalar representation. A deterministic measurement is then a read and a random one a single pass over the columns, and the margins on circuits with measurements come from this pass (Section~\ref{sec:bench}).

\subsection{Columns are adjoint diagrams}
For a Pauli string $D$ write $x_q(D),z_q(D)\in\{0,1\}$ for its bits on wire $q$. Fix a proper configuration $\mathcal{D}$ and a Clifford $U$ with $\Dx{i}=UX_iU^\dagger$, $\Dz{i}=UZ_iU^\dagger$ (every proper configuration is of this form). Write $\Zhat{q}=U^\dagger Z_qU$ and $\Xhat{q}=U^\dagger X_qU$ for the normal forms of the adjoint diagrams. Throughout, a hat marks a quantity of an adjoint diagram, and the plain letters belong to rows, strings and outcomes.

\begin{proposition}[Columns are adjoint diagrams]\label{prop:adjoint}
For all wires $q$ and $i$,
\[
x_i(\Zhat{q})=x_q(\Dz{i}),\qquad z_i(\Zhat{q})=x_q(\Dx{i}),\qquad
x_i(\Xhat{q})=z_q(\Dz{i}),\qquad z_i(\Xhat{q})=z_q(\Dx{i}).
\]
That is, the column $\mathbf{x}_q$ of the configuration, read as a bit vector over the $2n$ rows, is the pair ($z$-bits, $x$-bits) of $\Zhat{q}$, and the column $\mathbf{z}_q$ is that of $\Xhat{q}$.
\end{proposition}
\begin{proof}
$\Zhat{q}$ anticommutes with $Z_i$ exactly when $Z_q$ anticommutes with $UZ_iU^\dagger=\Dz{i}$, that is, when $x_q(\Dz{i})=1$, and a Pauli string anticommutes with $Z_i$ exactly when its $x$-bit on wire $i$ is $1$. Likewise $\Zhat{q}$ anticommutes with $X_i$ when $Z_q$ anticommutes with $\Dx{i}$, which is $x_q(\Dx{i})=1$, and a string anticommutes with $X_i$ when its $z$-bit on $i$ is $1$. The two statements for $\Xhat{q}$ follow with $Z_q$ replaced by $X_q$.
\end{proof}

\begin{figure}[htbp]\centering\includegraphics[width=0.9\linewidth]{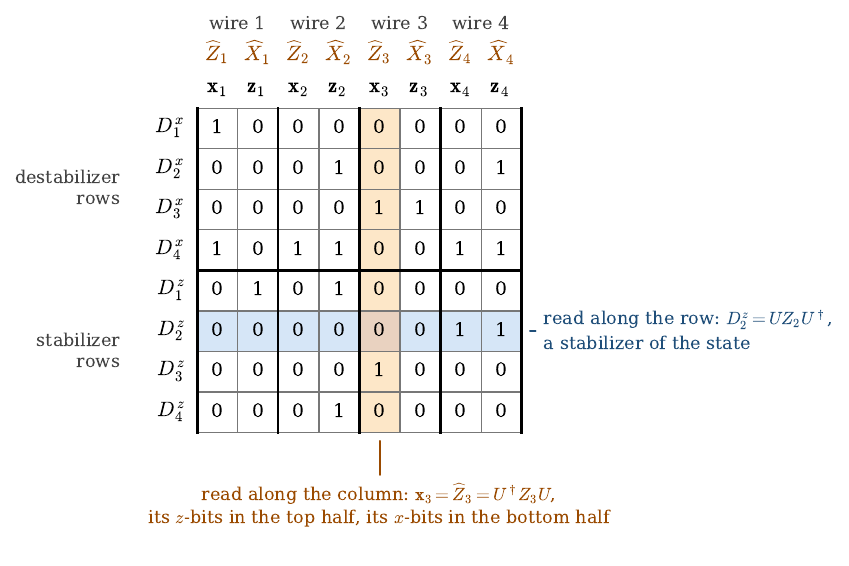}
\caption{The configuration of a 4-qubit circuit, read along its rows $\Dx{i}$, $\Dz{i}$ and along its columns $\mathbf{x}_q$, $\mathbf{z}_q$. Read along a row it is a stabilizer or destabilizer of the state, here $\Dz{2}=UZ_2U^\dagger$. Read along a column it is an adjoint diagram, here $\mathbf{x}_3=\Zhat{3}=U^\dagger Z_3U$, with the $z$-bits in the destabilizer half and the $x$-bits in the stabilizer half (Proposition~\ref{prop:adjoint}).}\label{fig:duality}\end{figure}

In tableau language the proposition is the identity that the symplectic inverse of a symplectic matrix is its transpose up to the swap of the $x$ and $z$ blocks. What is new is its use. The configuration of $U$ and the configuration of $U^\dagger$ (rows $\Xhat{q},\Zhat{q}$) are one table read along rows or along columns. \ultsim\ stores that one table, $2n$ columns of $2n$ bits, two per wire, and never transposes it. Figure~\ref{fig:duality} shows the two readings on a small example.

\subsection{Scalars of the adjoint diagrams}\label{sec:scalars}
The rules of Section~\ref{sec:measurement} carry one scalar per row. \ultsim\ carries instead, for every wire $q$, the sign bit $\hat{s}_q$ of $\Zhat{q}$ and the sign bit $\hat{s}_{n+q}$ of $\Xhat{q}$. It also carries the numbers of $Y$ boxes of $\Zhat{q}$ and $\Xhat{q}$ modulo $4$, which give the phase of a product of columns (Lemma~\ref{lem:ycount}). In the symbolic setting the signs have symbolic parts $\hat\tau_q,\hat\tau_{n+q}$, bit vectors over the outcome symbols. For rule G, a gate $C$ after $U$ turns $U^\dagger PU$, for $P$ one of $X_q$ and $Z_q$, into $U^\dagger(C^\dagger PC)U$. Since $C^\dagger PC$ is a product of at most two of $X_a,Z_a,X_b,Z_b$ for the wires $a,b$ of the gate, a gate replaces one or two adjoint columns by products of adjoint columns:
\begin{equation}\label{eq:gates}
\begin{aligned}
H_a&:\ \Zhat{a}\leftrightarrow\Xhat{a}, &
S_a&:\ \Xhat{a}\mapsto -\imath\,\Xhat{a}\Zhat{a},\\
X_a&:\ \Zhat{a}\mapsto-\Zhat{a}, &
Z_a&:\ \Xhat{a}\mapsto-\Xhat{a},\\
C(X)_{c\to t}&:\ \Zhat{t}\mapsto\Zhat{c}\Zhat{t},\ \ \Xhat{c}\mapsto\Xhat{c}\Xhat{t}, &
C(Z)_{a,b}&:\ \Xhat{a}\mapsto\Xhat{a}\Zhat{b},\ \ \Xhat{b}\mapsto\Xhat{b}\Zhat{a},
\end{aligned}
\end{equation}
with $S_a^\dagger$ acting as $S_a$ with $+\imath$ in place of $-\imath$, $Y_a$ negating both $\Zhat{a}$ and $\Xhat{a}$, and $\mathrm{SWAP}$ exchanging the two columns of one wire with those of the other. The bits of a product are the sums modulo $2$ of the bits of the factors, the same word operations as in Section~\ref{sec:rows}. In the symbolic setting the symbolic parts of the factors are added modulo $2$ in the same way. The scalar of a product is the product of the scalars of the factors times the phase collected by rule N1 over all wires. The two ways of keeping the scalars differ in that phase. For the rows it is one more bitwise operation on the sign vector $\mathbf{s}$. For the adjoint columns it is a count over all the words of the column, which we compute from the $Y$ counts.

\begin{lemma}[Phase of a product]\label{lem:ycount}
For Hermitian Pauli strings $P$ and $Q$ with bits $(x_P,z_P)$ and $(x_Q,z_Q)$, let $R$ be the Hermitian string with bits $(x_P\oplus x_Q,z_P\oplus z_Q)$ and let $\Ycount(\cdot)$ count the $Y$ boxes. Then $PQ=\imath^{k}R$ with
\[
k=\Ycount(P)+\Ycount(Q)-\Ycount(R)+2\,(z_P\cdot x_Q) \pmod 4 .
\]
\end{lemma}
\begin{proof}
$P=\imath^{\Ycount(P)}X^{x_P}Z^{z_P}$ and likewise for $Q$ and $R$. Commuting $Z^{z_P}$ past $X^{x_Q}$ gives $(-1)^{z_P\cdot x_Q}$, and $X^{x_P}X^{x_Q}=X^{x_P\oplus x_Q}$, $Z^{z_P}Z^{z_Q}=Z^{z_P\oplus z_Q}$.
\end{proof}

So a gate costs, per word of each column it touches, the addition of the bits, one count of $Y$ boxes and one parity. The $Y$ counts are stored for every column and updated with the gate, and the updates of the stored scalars that follow from~\eqref{eq:gates} and the lemma are listed in Appendix~\ref{app:gates}.

\subsection{Rule M1 reads an expectation value}\label{sec:m1}
In the Heisenberg picture the statistics of a measurement of $Z_a$ on $U\ket{0^n}$ are carried by the observable propagated back through the circuit: the outcome $s$ has probability $\tfrac12\big(1+(-1)^s\langle Z_a\rangle\big)$ with
\[
\langle Z_a\rangle=\bra{0^n}U^\dagger Z_aU\ket{0^n}=\bra{0^n}\Zhat{a}\ket{0^n}.
\]
For a Pauli string with scalar $\lambda$ and boxes $\sigma_q$, $\bra{0^n}\lambda\bigotimes_q\sigma_q\ket{0^n}=\lambda\prod_q\bra0\sigma_q\ket0$, which is $\lambda$ when every box is $\eye$ or $Z$ and $0$ as soon as one box is $X$ or $Y$. The scalar that \ultsim\ keeps for a column with no $X$ or $Y$ box is therefore the expectation value of its observable, and the two cases of Definition~\ref{def:measrules} are $|\langle Z_a\rangle|=1$ and $\langle Z_a\rangle=0$.

\begin{lemma}\label{lem:m1}
$\mathcal{A}=\emptyset$ exactly when $\Zhat{a}$ has no $X$ or $Y$ box, that is, when $\langle Z_a\rangle=\pm1$. Then $\Zhat{a}=(-1)^sZ_{\mathcal{B}}$ with $Z_{\mathcal{B}}=\prod_{i\in \mathcal{B}}Z_i$ and $s$ the outcome of rule M1, so $\langle Z_a\rangle=(-1)^s$ is the stored sign of column $a$. In the symbolic setting $\Zhat{a}=(-1)^{c\oplus\tau}Z_{\mathcal{B}}$ with $c$ and $\tau$ the constant and the parity of the detector that rule M1 returns. If $\mathcal{A}\neq\emptyset$ then $\langle Z_a\rangle=0$: the outcome is uniform and the state has to be conditioned on it, which is rule M2.
\end{lemma}
\begin{proof}
By Proposition~\ref{prop:adjoint}, $\mathcal{A}$ is the set of $X$ or $Y$ boxes of $\Zhat{a}$ and $\mathcal{B}$ the set of its $Z$ or $Y$ boxes, which gives the first equivalence and the last statement. For the value, rule M1 gives $E=\bigodot_{i\in \mathcal{B}}\Dz{i}=(-1)^sZ_a$ as operators. Conjugating both sides by $U^\dagger$ gives $U^\dagger EU=\prod_{i\in \mathcal{B}}U^\dagger\Dz{i}U=Z_{\mathcal{B}}$ and $U^\dagger Z_aU=\Zhat{a}$, so $\Zhat{a}=(-1)^sZ_{\mathcal{B}}$ and $\bra{0^n}\Zhat{a}\ket{0^n}=(-1)^s$.
\end{proof}

Rule M1 thus scans the stabilizer half of column $\mathbf{x}_a$, $\mathcal{O}(n/64)$ words, to see that no $X$ or $Y$ box is there. The outcome is then read: it is the stored $\hat s_a$ (with its symbolic part $\hat\tau_a$). The same reading gives the expectation of any Pauli observable $Q$ in the current state without measuring it. $U^\dagger QU=\prod_q\Xhat{q}^{\,x_q(Q)}\Zhat{q}^{\,z_q(Q)}\imath^{\,x_q(Q)z_q(Q)}$ is a product of up to $2|Q|$ adjoint columns, where $|Q|$ is the number of non-identity boxes of $Q$, its weight. The product takes $\mathcal{O}(|Q|\,n/64)$ word operations with rule N1 for the phases. Its expectation in $\ket{0^n}$ is its scalar if no $X$ or $Y$ box is left and $0$ otherwise. For a unitary circuit the same expectation is one rewriting of $U^\dagger QU$ (Section~\ref{sec:single}). Outcome probabilities $\tfrac12(1\pm\langle Z_a\rangle)\in\{0,\tfrac12,1\}$ follow without applying rule M2.

\subsection{Rule M2 is one Clifford per measurement}
Rule M2 replaces rows by products of rows. We call this update the collapse of the measurement. For the columns, all these products together are one conjugation by a Clifford $V$. Let $\mathcal{A}\neq\emptyset$, $p=\min \mathcal{A}$, $\Gamma=\Dz{p}$, $\mathcal{A}'=\mathcal{A}\setminus\{p\}$ and $\mathcal{B}'=\mathcal{B}\setminus\{p\}$. The adjoint diagrams have one wire for every row index, and wire $p$ is the pivot wire. By Proposition~\ref{prop:adjoint}, $\mathcal{A}$ is the set of $X$ or $Y$ boxes of $\Zhat{a}$ and $\mathcal{B}$ the set of its $Z$ or $Y$ boxes.

\begin{proposition}[The collapse Clifford]\label{prop:collapse}
Let
\[
V=\Big(\prod_{k\in \mathcal{A}'}C(X)_{p\to k}\Big)\Big(\prod_{j\in \mathcal{B}'}C(Z)_{p,j}\Big)\,h_p\,X_p^{f},
\]
where, with $[\,\cdot\,]$ the indicator of a condition, $h_p=H$ if $[p\in \mathcal{B}]\oplus\big(|\mathcal{A}'\cap \mathcal{B}'|\bmod 2\big)=0$ and $h_p=SH$ otherwise, and $f\in\{0,1\}$ is fixed by $VZ_pV^\dagger=(-1)^s\Zhat{a}$. Then the configuration of $UV$ is the configuration that rule M2 produces from the configuration of $U$ with outcome $s$.
\end{proposition}
\begin{proof}
The rows of $UV$ are $U(VPV^\dagger)U^\dagger$ for $P=X_i,Z_i$. For $k\in \mathcal{A}'$, $VZ_kV^\dagger=Z_pZ_k$: $X_p^f$ and $h_p$ act on wire $p$ only, $C(Z)_{p,j}$ fixes $Z_k$, and $C(X)_{p\to k}$ sends $Z_k$ to $Z_pZ_k$ while the other $C(X)$'s fix both factors. Hence ${\Dz{k}}'=U Z_pZ_kU^\dagger=\Gamma\odot\Dz{k}$, step 1. For $j\in \mathcal{B}'$, $VX_jV^\dagger=Z_pX_j$ by $C(Z)_{p,j}$, the $C(X)$'s fixing $Z_p$ and a target $X_j$, so ${\Dx{j}}'=\Gamma\odot\Dx{j}$, step 2. For $p$, $VX_pV^\dagger=Z_p$ since both $H$ and $SH$ send $X$ to $Z$ and the controlled gates fix $Z_p$, so ${\Dx{p}}'=\Gamma$. Finally, for $VZ_pV^\dagger$, $X_p^f$ gives $(-1)^fZ_p$ and $h_p$ sends $Z_p$ to $X_p$ or $Y_p$. The $C(Z)$'s then attach $Z_j$ for $j\in \mathcal{B}'$, and the $C(X)$'s attach $X_k$ for $k\in \mathcal{A}'$ and, for $k\in \mathcal{A}'\cap \mathcal{B}'$, send the attached $Z_k$ to $Z_pZ_k$. The result has $X$ boxes on $\mathcal{A}$ and $Z$ boxes on $\mathcal{B}\setminus\{p\}$, and on wire $p$ the box $X$ or $Y$ according to $h_p$ composed with $|\mathcal{A}'\cap \mathcal{B}'|$ factors $Z_p$. The choice of $h_p$ makes it $Y$ exactly when $p\in \mathcal{B}$, so the boxes are those of $\Zhat{a}$, and $f$ fixes the sign. Thus ${\Dz{p}}'=UVZ_pV^\dagger U^\dagger=(-1)^sU\Zhat{a}U^\dagger=(-1)^sZ_a$, step 3. Rows with $i\notin \mathcal{A}$ and $j\notin \mathcal{B}\cup\{p\}$ are fixed by $V$.
\end{proof}

\begin{figure}[htbp]\centering\includegraphics[width=0.85\linewidth]{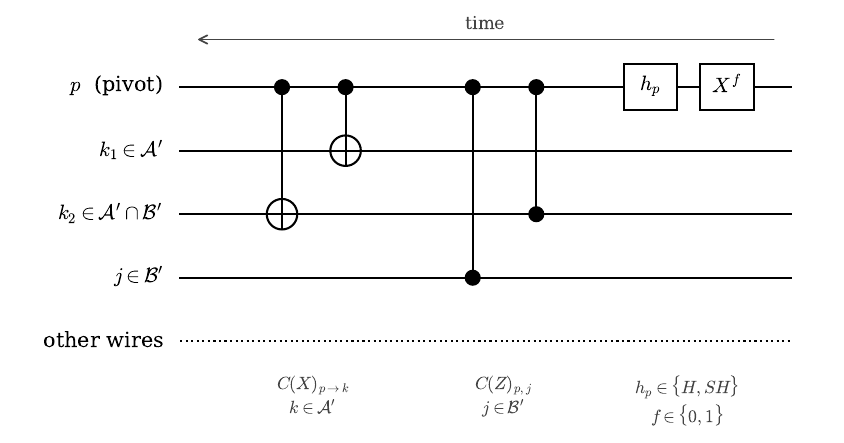}
\caption{The collapse Clifford $V$ of Proposition~\ref{prop:collapse}, drawn in the order of its product, time running right to left: $X^f$ and $h_p$ act first on the pivot wire, then one $C(Z)$ from the pivot to every wire of $\mathcal{B}'$ and one $C(X)$ from the pivot to every wire of $\mathcal{A}'$. Rule M2 applied to the configuration of $U$ gives the configuration of $UV$, so every adjoint column $R$ becomes $V^\dagger R\,V$.}\label{fig:collapse}\end{figure}

The adjoint columns of $UV$ are $V^\dagger R\,V$ for the adjoint columns $R$ of $U$ (Figure~\ref{fig:collapse}). Each column is updated on its own, by the conjugation of one Pauli string by $V$, and the scalar of $V^\dagger R\,V$ depends only on $R$. Writing $(x_i,z_i)$ for the bits of $R$, conjugation by the gates of $V$ in order acts as follows. $C(X)_{p\to k}$ maps $(x_k,z_p)$ to $(x_k\oplus x_p,\,z_p\oplus z_k)$ and flips the sign when $x_pz_k(1\oplus x_k\oplus z_p)=1$ (rules R8 and R11 of Table~\ref{tab:rules}, the sign in the last line of the formulas of Section~\ref{sec:rows}). $C(Z)_{p,j}$ maps $(z_j,z_p)$ to $(z_j\oplus x_p,\,z_p\oplus x_j)$ and flips the sign when $x_px_j(z_p\oplus z_j)=1$. $h_p$ permutes the box on wire $p$ ($H$: $X\leftrightarrow Z$ and $Y\to-Y$, while $(SH)^\dagger$: $X\to Y\to Z\to X$ without sign). $X_p^f$ flips the sign when $f z_p=1$. The steps change $z_p$, and the sign of each step depends on it. This sequential dependence disappears:

\begin{lemma}[Sign of the collapse]\label{lem:sign}
Let $R$ have $x_p=1$ and let $\eta=|\{k\in \mathcal{A}':z_k=1\}|$, $\eta'=|\{j\in \mathcal{B}':x_j'=1\}|$ with $x'$ the bits after the $C(X)$ step. Then the $C(X)$ step flips the sign of $R$ by
\[
\bigoplus_{k\in \mathcal{A}'}z_k(1\oplus x_k\oplus z_p)\ \oplus\ \binom{\eta}{2}\bmod 2,
\]
and the $C(Z)$ step by $\bigoplus_{j\in \mathcal{B}'}x'_j(z_p'\oplus z_j)\oplus\binom{\eta'}{2}\bmod 2$, with $z_p'$ the bit after the $C(X)$ step. If $x_p=0$, neither step changes the sign, and only the bit $z_p$ changes.
\end{lemma}
\begin{proof}
All $C(X)$'s share the control $p$, so $x_p$ is constant and the only bit that moves during the step is $z_p$, which after the first $l$ gates equals $z_p\oplus z_{k_1}\oplus\dots\oplus z_{k_l}$. The $l$-th flip is $z_{k_l}(1\oplus x_{k_l}\oplus z_p\oplus\bigoplus_{l'<l}z_{k_{l'}})$. Summing over $l$, the terms $z_{k_l}z_{k_{l'}}$ with $l'<l$ count the pairs among the $\eta$ ones, $\binom{\eta}{2}$. The $C(Z)$ step is identical with $x_j$ in place of $z_k$. If $x_p=0$ every flip condition has the factor $x_p$.
\end{proof}

So a column with $x_p=1$ is updated in one pass over its words, bits and sign together (Appendix~\ref{app:collapse}). The sign $f$ is read off the measured column, since $V^\dagger\Zhat{a}V=(-1)^sZ_p$ by Proposition~\ref{prop:collapse}. The bits on the pivot wire are fixed by rule M2:

\begin{lemma}[The pivot wire is fixed by the rule]\label{lem:pivotbits}
After rule M2, for every column $q$ the bit of row $\Dx{p}$ in $\mathbf{x}_q$ (resp.\ $\mathbf{z}_q$) is $x_q(\Gamma)$ (resp.\ $z_q(\Gamma)$), and the bit of row $\Dz{p}$ is $0$ (resp.\ $\delta_{qa}$). In particular, a column with $x_p=0$ changes on wire $p$ only, with no sign change.
\end{lemma}
\begin{proof}
Step 3 of rule M2 sets $\Dx{p}=\Gamma$ and $\Dz{p}=\pm Z_a$, and the first statement reads off their bits. For a column with $x_p=0$ the updates of Lemma~\ref{lem:sign} change only the bit $z_p$ and its sign is unchanged, so only the two bits on wire $p$, which the first statement gives, are written.
\end{proof}

Since $x_p(\Zhat{q})=x_q(\Gamma)$ and $x_p(\Xhat{q})=z_q(\Gamma)$, a random measurement costs $\mathcal{O}(n/64)$ word operations for each wire on which $\Gamma$ has an $X$ or $Y$ box (column $\mathbf{x}_q$) or a $Z$ or $Y$ box (column $\mathbf{z}_q$). Every other column costs $\mathcal{O}(1)$. For a scrambled state that is about $n$ columns in all, $\mathcal{O}(n^2/64)$ word operations, as in~\cite{AD04,Gid21}. For a sparse $\Gamma$, as in syndrome extraction, it is $\mathcal{O}(n)$ in all.

\subsection{Many collapses in one pass}\label{sec:batch}
The update of a column needs no other column, so the collapses of several measurements can be applied to a column one after the other, and the columns can be visited in any order. \ultsim\ therefore keeps the collapses pending, each as the data of its Clifford $V$ of Proposition~\ref{prop:collapse}, and applies them to a column only when that column is needed: the measured column at a measurement, the columns a gate or a correction touches. All columns are brought up to date only before a long run of gates or when 64 collapses are pending. This is one parallel pass, in which each column is loaded once and carried through the whole list while it sits in cache. A column with no $x$-bit on any pending pivot is recognized by one test and skipped. A column that a collapse does change is updated only in the words where $\mathcal{A}'$ or $\mathcal{B}'$ has a bit, which are few in the sparse states of error-correction circuits. For the measurement of every qubit of a $10^4$-qubit state, whose configuration of $50$\,MB does not fit in cache, the table is streamed from memory $10^4/64$ times instead of $10^4$ times, and the pass becomes compute-bound, limited by computation and no longer by memory.

\subsection{Rule M3 and the symbolic run}
Rule M3 applies a Pauli correction $Q$ when the outcome $s_k$ is $1$. Applying $Q$ after $U$ turns $\Zhat{q}$ into $U^\dagger QZ_qQU=\pm\Zhat{q}$, with the sign $-1$ exactly when $Q$ has an $X$ or $Y$ box on $q$. Likewise $\Xhat{q}$ flips when $Q$ has a $Z$ or $Y$ box on $q$. In the symbolic setting every scalar has a numeric part and a symbolic part, a bit vector over the outcome symbols. Rule M3 therefore multiplies $\mathcal{O}(|Q|)$ stored scalars by $(-1)^{s_k}$: the constant of $s_k$ is added to their numeric part and its symbols to their symbolic part. Rule M1 returns the two parts of column $a$: the outcome is $s_j=\hat s_a\oplus\bigoplus_k(\hat\tau_a)_k\,s_k$, which is the detector of Corollary~\ref{cor:detectors}. Rule M2 creates the symbol $s_j$, and its collapse writes it into the configuration through the sign $f$. The columns that end with a $Z$ or $Y$ box on the pivot wire get $e_j\oplus\hat\tau_a$ added to their symbolic part, $e_j$ the unit vector of $s_j$. After the run every outcome is an affine function over $\mathbb{F}_2$ of the $m_{\mathrm{rand}}=m-m_{\mathrm{det}}$ symbols of the random outcomes. Any number of shots is then one product with the matrix of this function, and its rows for the deterministic outcomes are the detectors.

\ultsim\ stores the symbolic parts with one bit per random symbol, not one bit per measurement, and the record keeps for every outcome its constant and its row over the symbols. On circuits whose outcomes are mostly deterministic, such as the syndrome extraction of a code, this is the difference between rows of $m$ and of $m_{\mathrm{rand}}$ bits. For the surface-code memory of Section~\ref{sec:bench} it is a factor of about the code distance $d$ in the memory of the record and in the symbolic work of every gate. The rows of the record are sparse: a deterministic outcome is the sum modulo $2$ of the few symbols of its row, and shots are drawn 64 at a time, one per bit of a word.

\subsection{The rows and their scalars}\label{sec:forward}
The rules of Section~\ref{sec:measurement} are stated for rows, so a row and its scalar must be recoverable from the columns. The bits of a row are already in the table: by Proposition~\ref{prop:adjoint} they are the bits of the columns read along the row. For the scalar $\lambda$ of a row $D=\lambda\bigotimes_q\sigma_q$, the diagram $U^\dagger DU$ is exactly $X_i$ or $Z_i$, so that $U^\dagger(\bigotimes_q\sigma_q)U$ is $\lambda^{-1}X_i$ or $\lambda^{-1}Z_i$, while
\[
U^\dagger\Big(\prod_q\sigma_q\Big)U=\prod_q U^\dagger\sigma_qU=\prod_q \Xhat{q}^{\,x_q(D)}\,\Zhat{q}^{\,z_q(D)}\,\imath^{\,x_q(D)z_q(D)}
\]
is a product of adjoint columns with known scalars, whose phase Lemma~\ref{lem:ycount} computes. The scalar of $D$ is the inverse of that phase. It takes $\mathcal{O}(n^2/64)$ word operations per row and $\mathcal{O}(n^3/64)$ for the whole configuration, and \ultsim\ computes it on demand.

\section{Implementation and verification}\label{sec:impl}

\ultsim\ is a Python module with a C library. The library holds the kernels, the inner loops of Sections~\ref{sec:bits} and~\ref{sec:engine}. The kernels are compiled for the machine they run on and work on 256 bits at a time, with the vector instructions of x86 processors and of Apple silicon. Long gate sequences are cut into blocks of rows that stay in cache, the collapse pass is cut over columns, and a pool of threads runs both. Results do not depend on the number of threads. Every kernel has a pure-Python counterpart, which serves as fallback and as reference.

The implementation is verified at four levels. Every word formula of Section~\ref{sec:rows} is checked against Table~\ref{tab:rules}, and every rule of that table against $2\times2$ and $4\times4$ matrices. The configuration after random circuits with measurements is compared, row by row and scalar by scalar, with a literal implementation of Definitions~\ref{def:measrules} and~\ref{def:symbolic} on Pauli strings. Outcomes, detectors and shots are compared with dense state-vector simulation of small circuits on every branch, and with \stim\ and Qiskit on the tasks they share. The C kernels are compared bit for bit with their Python counterparts.

\section{Performance}\label{sec:bench}

This section times \ultsim\ against \stim\ and Qiskit. The gate tasks time the word operations of Section~\ref{sec:bits}, and the measurement tasks time the reads and passes of Section~\ref{sec:engine}.

\paragraph{Method.}
Every simulator receives the same circuit, already built in its own format, so that conversion is not timed. The outputs of the simulators are compared before a timing is kept. Each timing is the minimum of several runs, the first discarded, or one run once a run takes more than two seconds. A simulator is skipped at sizes where its extrapolated time exceeds a budget or its memory exceeds the machine's. A skipped entry appears as the extrapolation in parentheses or as ``mem.'', and ``--'' marks a size at which a simulator was not run.

Random circuits have $t=20n$ gates drawn uniformly from $\{H,S,S^\dagger,X,Y,Z,C(X)\}$, two-qubit gates on uniformly random pairs. About $3n$ of these gates are $C(X)$, so the circuits are shallow. Their stabilizers have a mean weight of about $27$ at every size, so most collapses touch few columns. A second random family is fully scrambled: $t=200n$ gates, after which every stabilizer has weight about $3n/4$ and every collapse changes about half of the columns. The structured family is the distance-$d$ repetition code in the $X$ basis: $d$ data qubits in $\ket{+}$, $d-1$ ancillas, ten rounds of $Z_iZ_{i+1}$ parity measurements with reset, then the data measured. The first round has $d-1$ random outcomes, and the later rounds repeat them deterministically. Two further families are the benchmark circuits of the \stim\ paper~\cite{Gid21}. The first is its rotated surface-code memory in the $Z$ basis, distance $d$ with $d$ rounds, imported from \stim's circuit format. \ultsim\ runs a reset as a measurement followed by a conditional flip. The second is its random-circuit family: $n$ layers, each a random $H$, $S$ or identity on every qubit, a random pairing of the qubits joined by $C(X)$ gates, and $5\%$ of the qubits measured in a random basis, then every qubit measured. For the surface code three things are timed. One shot compares \stim's \texttt{TableauSimulator} with one concrete run of \ultsim, a run with outcomes $0$ and $1$ in place of symbols. A thousand shots compare \stim's sampler, a Pauli-frame simulator, with the symbolic run of \ultsim\ followed by $1000$ shots from the record. On the laptop $10^5$ shots are timed too, drawn in batches of $1000$ on both sides.

\paragraph{Machines.}
The laptop is an Apple M2 with 8 cores and 8\,GiB of memory, running \ultsim\ on 4 threads. The large sizes ran on one node of a cluster, an AMD EPYC 9555, on 120 hardware threads with 600\,GiB of memory, running \ultsim\ on 120 threads. The sizes beyond that ran on a second machine, an AMD EPYC 7663 with 1000\,GiB of memory, on the 32 cores of one socket, running \ultsim\ on 64 threads. \stim\ 1.16.0 is single-threaded and was compiled for the CPU on both servers. On the laptop it is the prebuilt package, which has no vector instructions on that processor. Qiskit is version 2.5.2, with Qiskit Aer 0.17.2 on the laptop and 0.18.2 on the servers. On the laptop a run had a budget of one minute. On the servers it had two hours, and six for the random circuits with measurements.

\begin{figure}[htbp]\centering\benchfig{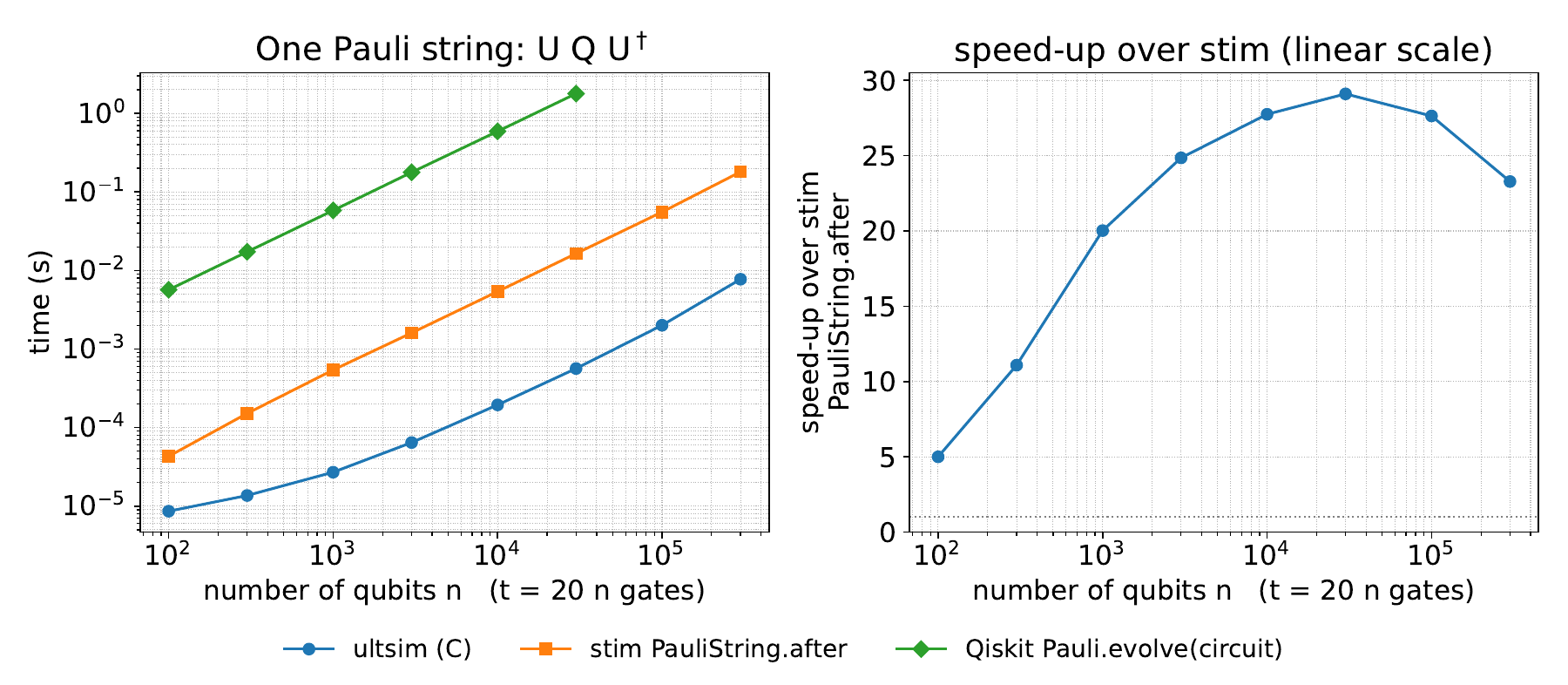}{1.0}\caption{One Pauli string $UQU^\dagger$ through $20n$ random gates, laptop. Left: time. Right: speed-up over \stim.}\label{fig:pauli}\end{figure}

\paragraph{One Pauli string.}
Table~\ref{tab:pauli} and Figure~\ref{fig:pauli} compare the loop of Section~\ref{sec:single} with \texttt{PauliString.after} of \stim\ and \texttt{Pauli.evolve} of Qiskit. On the laptop the loop is up to $29\times$ faster than \stim. On the cluster node \ultsim\ is $15$ to $28\times$ faster than \stim\ up to $10^7$ qubits, where a string through $2\times10^8$ gates takes $0.36$\,s against $7.3$\,s. A $10^8$-qubit circuit, a size \stim\ does not accept, takes $6.5$\,s.

\begin{table}[htbp]\centering
\caption{One Pauli string $UQU^\dagger$ through $20n$ random gates. Times in ms (s where marked). ``n/a'': \stim\ takes at most $2^{24}$ qubits.}\label{tab:pauli}
\begin{adjustbox}{max width=\linewidth}
\begin{tabular*}{\linewidth}{@{\extracolsep{\fill}}rrrr@{}}
\toprule
$n$ & ultsim & stim & Qiskit evolve \\
\midrule
\multicolumn{4}{l}{\emph{laptop, 4 threads}} \\
100 & 0.00863 & 0.0431 & 5.68 \\
300 & 0.0137 & 0.152 & 17.3 \\
1000 & 0.027 & 0.541 & 58.1 \\
3000 & 0.0645 & 1.6 & 178 \\
10000 & 0.195 & 5.4 & 590 \\
30000 & 0.565 & 16.4 & 1.79\,s \\
100000 & 2.01 & 55.5 & -- \\
300000 & 7.74 & 180 & -- \\
\midrule
\multicolumn{4}{l}{\emph{cluster node, 120 threads}} \\
1000 & 0.0186 & 0.512 & 58 \\
10000 & 0.318 & 4.81 & 580 \\
100000 & 3.24 & 72.8 & 6.04\,s \\
1000000 & 39.8 & 770 & -- \\
10000000 & 363 & 7.33\,s & -- \\
100000000 & 6.54\,s & n/a & -- \\
\bottomrule
\end{tabular*}
\end{adjustbox}

\end{table}

\begin{figure}[htbp]\centering\benchfig{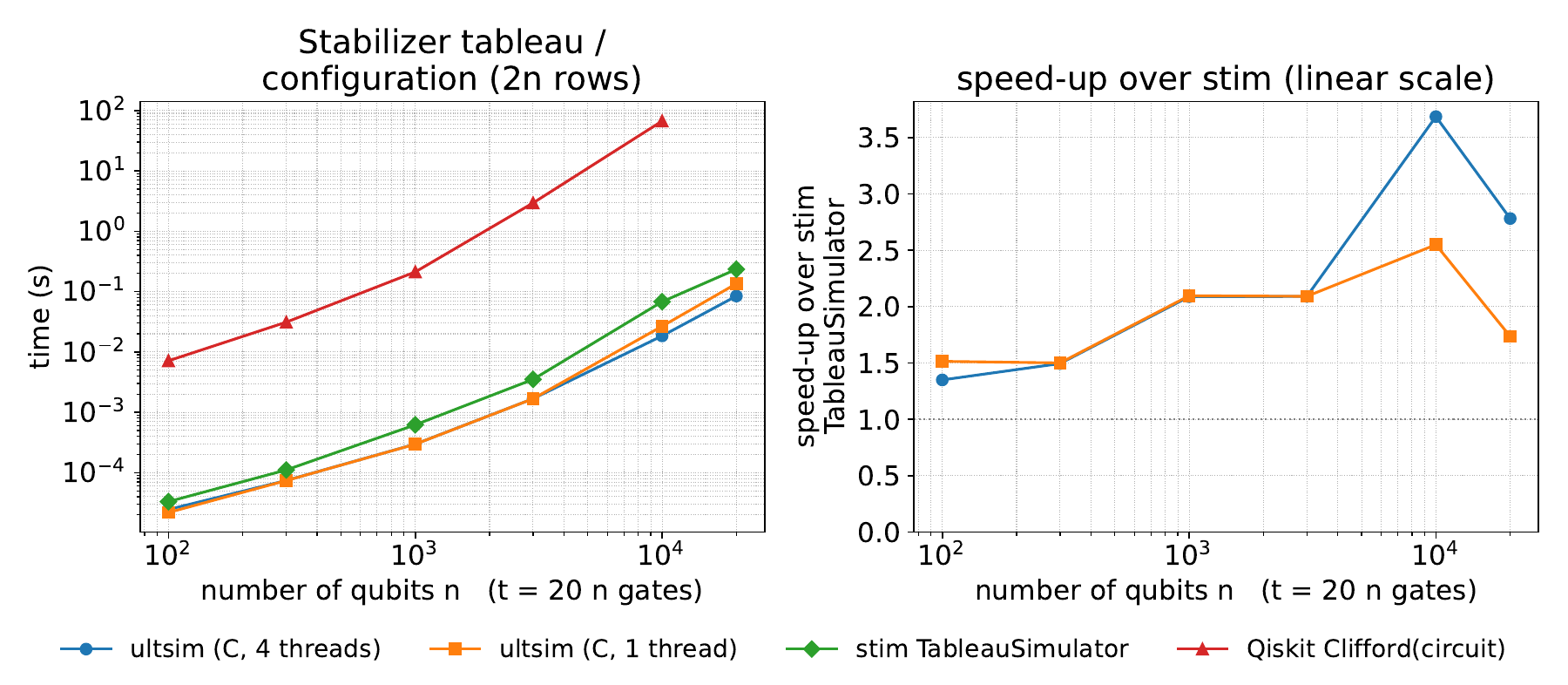}{1.0}\caption{The full configuration, gates alone, laptop. Left: time. Right: speed-up over \stim.}\label{fig:tableau}\end{figure}

\paragraph{Gates alone.}
Table~\ref{tab:tableau} and Figure~\ref{fig:tableau} time the full configuration of a random circuit without measurements, that is rule G alone, for \ultsim\ with one and with all threads, for \stim's \texttt{TableauSimulator} and for Qiskit's \texttt{Clifford}. Here every gate of \ultsim\ also counts the $Y$ boxes of the columns it changes (Section~\ref{sec:scalars}), and with all threads \ultsim\ is still ahead of \stim\ at every size. On one thread the margin is $1.5$ to $2.5\times$ on the laptop. On the cluster node, on one thread, \ultsim\ matches \stim\ at $3\times10^4$ qubits and is $1.2$ to $2\times$ ahead at the other sizes. Threads help on wide tables, where the memory system sets the pace once the table is above the cache. On the laptop four threads give up to $1.6\times$ over one thread, which makes $3.7\times$ over \stim\ at $10^4$ qubits and $2.8\times$ at $2\times10^4$. On the cluster node the threaded pass is slower than the one-thread pass at $10^4$ qubits, where the table fits in the cache of that machine and the fixed cost of starting the threads shows. With 120 threads the configuration of $10^6$ qubits, $500$\,GB, is built $9\times$ faster than by \stim. The second machine builds the $1.2\times10^6$-qubit configuration, $720$\,GB, $3.4\times$ faster than \stim.

\begin{table}[htbp]\centering
\caption{The full configuration, gates alone ($2n$ rows, $20n$ gates). Times in ms (s and h where marked). At $1.2\times10^6$ qubits the $720$\,GB configuration exceeds the memory of one socket of the second machine, so every method there runs partly on remote memory.}\label{tab:tableau}
\begin{adjustbox}{max width=\linewidth}
\begin{tabular*}{\linewidth}{@{\extracolsep{\fill}}rrrrr@{}}
\toprule
$n$ & ultsim, all threads & ultsim, 1 thread & stim & Qiskit Clifford \\
\midrule
\multicolumn{5}{l}{\emph{laptop, 4 threads}} \\
100 & 0.0245 & 0.0219 & 0.0331 & 7.14 \\
300 & 0.0742 & 0.0739 & 0.111 & 31.2 \\
1000 & 0.297 & 0.296 & 0.621 & 212 \\
3000 & 1.68 & 1.68 & 3.51 & 2.94\,s \\
10000 & 18.4 & 26.7 & 68 & 67\,s \\
20000 & 84.4 & 135 & 235 & (405\,s) \\
\midrule
\multicolumn{5}{l}{\emph{cluster node, 120 threads}} \\
1000 & 0.249 & 0.248 & 0.469 & 176 \\
10000 & 29.7 & 22.1 & 43.3 & 41.1\,s \\
30000 & 282 & 415 & 410 & 417\,s \\
100000 & 931 & 2.66\,s & 3.88\,s & 1.8\,h \\
300000 & 5.14\,s & 21.1\,s & 25.7\,s & -- \\
1000000 & 36.4\,s & 214\,s & 335\,s & -- \\
\midrule
\multicolumn{5}{l}{\emph{second machine, 64 threads}} \\
1200000 & 436\,s & 1701\,s & 1483\,s & -- \\
\bottomrule
\end{tabular*}
\end{adjustbox}

\end{table}

\begin{figure}[htbp]\centering\benchfig{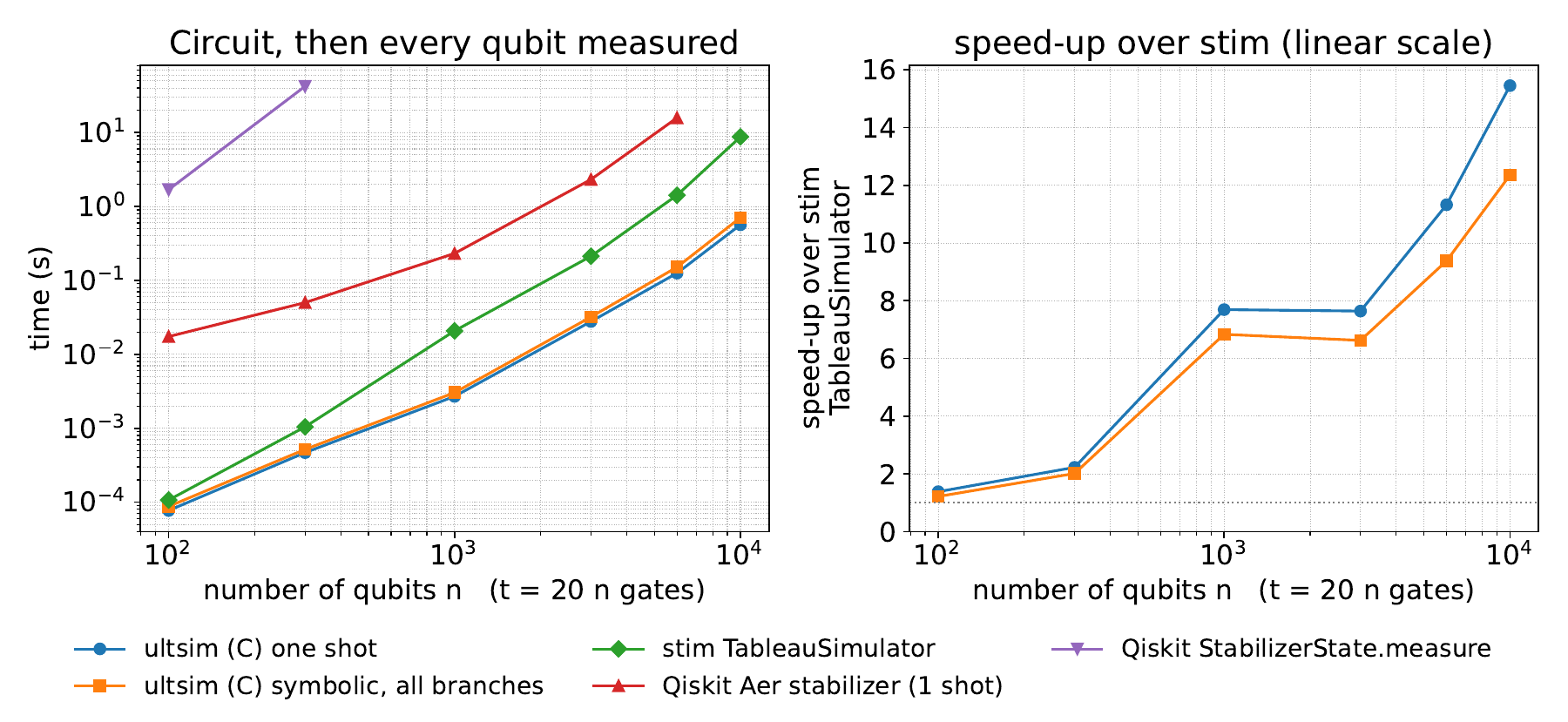}{1.0}\\[1mm]\benchfig{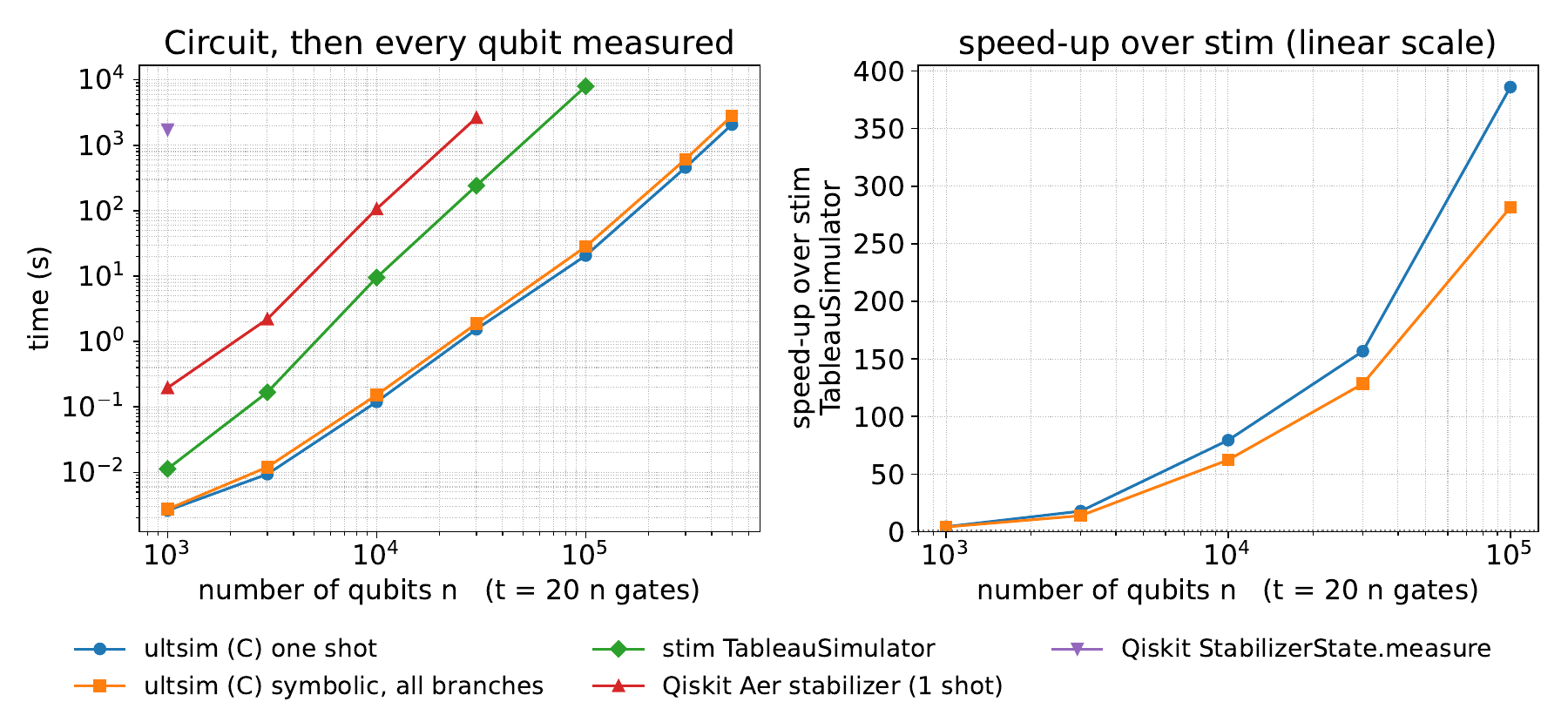}{1.0}\caption{Random circuit ($20n$ gates), then every qubit measured. Top: laptop. Bottom: cluster node. Left: time. Right: speed-up over \stim.}\label{fig:measure}\end{figure}

\paragraph{Circuit, then every qubit measured.}
Table~\ref{tab:measure} and Figure~\ref{fig:measure} time the random circuit followed by the measurement of all $n$ qubits, about $90\%$ of them random outcomes. One shot is timed for \ultsim\ (concrete outcomes) and for \stim, and the symbolic run of \ultsim\ covers all $2^{m_{\mathrm{rand}}}$ branches at once. On the laptop \ultsim\ is $1.4\times$ faster than \stim\ at a hundred qubits, $2.2\times$ at three hundred, and $8$ to $15\times$ from a thousand on. The gap widens with $n$ for two reasons. The batching of Section~\ref{sec:batch} keeps the pass compute-bound once the configuration no longer fits the cache, and on these shallow states a collapse leaves most columns untouched, which the pass skips. On the cluster node \ultsim\ measures every qubit after a $10^5$-qubit circuit in $21$\,s against $2.2$\,hours for \stim, a factor of $386$. At $5\times10^5$ qubits \ultsim\ takes $34$ minutes where \stim's extrapolation is ten days. At $10^4$ qubits one thread of \ultsim\ is $6\times$ faster than \stim\ (Table~\ref{tab:threads}) and the threads supply the rest, because the collapse pass of Section~\ref{sec:batch} uses all of them. Qiskit's Aer stabilizer simulator and \texttt{StabilizerState.measure} are shown where they finish, Aer another order of magnitude slower than \stim.

\begin{table}[htbp]\centering
\caption{Random circuit ($20n$ gates), then every qubit measured. Times in ms (s, h, d and y where marked).}\label{tab:measure}
\begin{adjustbox}{max width=\linewidth}
\begin{tabular*}{\linewidth}{@{\extracolsep{\fill}}rrrrrr@{}}
\toprule
$n$ & \makecell[r]{ultsim,\\{}one shot} & \makecell[r]{ultsim,\\{}symbolic} & stim & Qiskit Aer & \makecell[r]{Qiskit\\{}StabilizerState} \\
\midrule
\multicolumn{6}{l}{\emph{laptop, 4 threads}} \\
100 & 0.0772 & 0.0877 & 0.107 & 17.4 & 1.69\,s \\
300 & 0.468 & 0.518 & 1.04 & 50.1 & 42.2\,s \\
1000 & 2.7 & 3.04 & 20.8 & 232 & (1436\,s) \\
3000 & 27.8 & 32 & 212 & 2.32\,s & (10\,h) \\
6000 & 125 & 151 & 1.42\,s & 15.8\,s & (3.2\,d) \\
10000 & 565 & 707 & 8.74\,s & (65.1\,s) & (14\,d) \\
\midrule
\multicolumn{6}{l}{\emph{cluster node, 120 threads}} \\
1000 & 2.61 & 2.73 & 11.3 & 196 & 1727\,s \\
3000 & 9.37 & 12 & 167 & 2.2\,s & (13\,h) \\
10000 & 120 & 152 & 9.51\,s & 106\,s & (20\,d) \\
30000 & 1.54\,s & 1.88\,s & 241\,s & 2636\,s & (1.5\,y) \\
100000 & 20.6\,s & 28.2\,s & 2.2\,h & (25\,h) & (55\,y) \\
300000 & 456\,s & 611\,s & (2.2\,d) & -- & -- \\
500000 & 2069\,s & 2808\,s & (9.8\,d) & -- & -- \\
\bottomrule
\end{tabular*}
\end{adjustbox}

\end{table}

\begin{figure}[htbp]\centering\benchfig{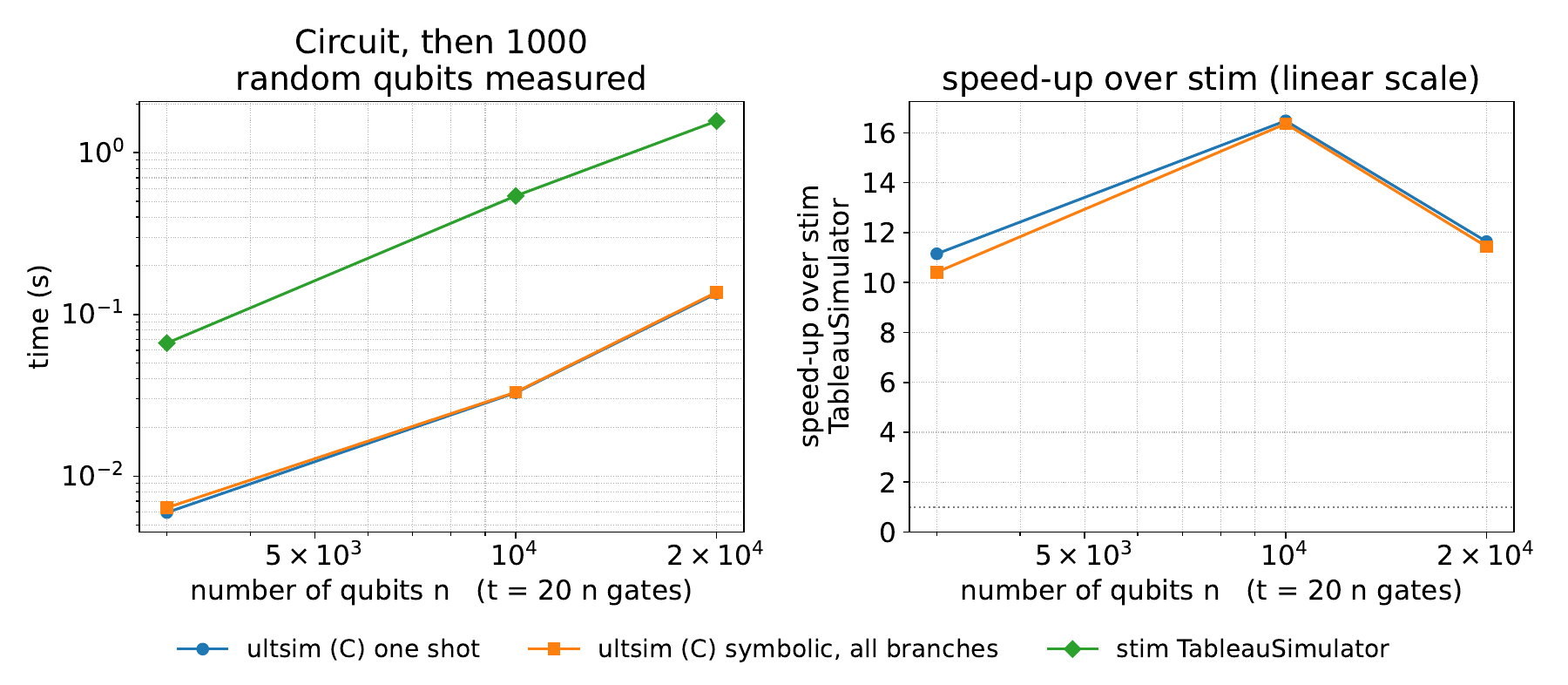}{1.0}\\[1mm]\benchfig{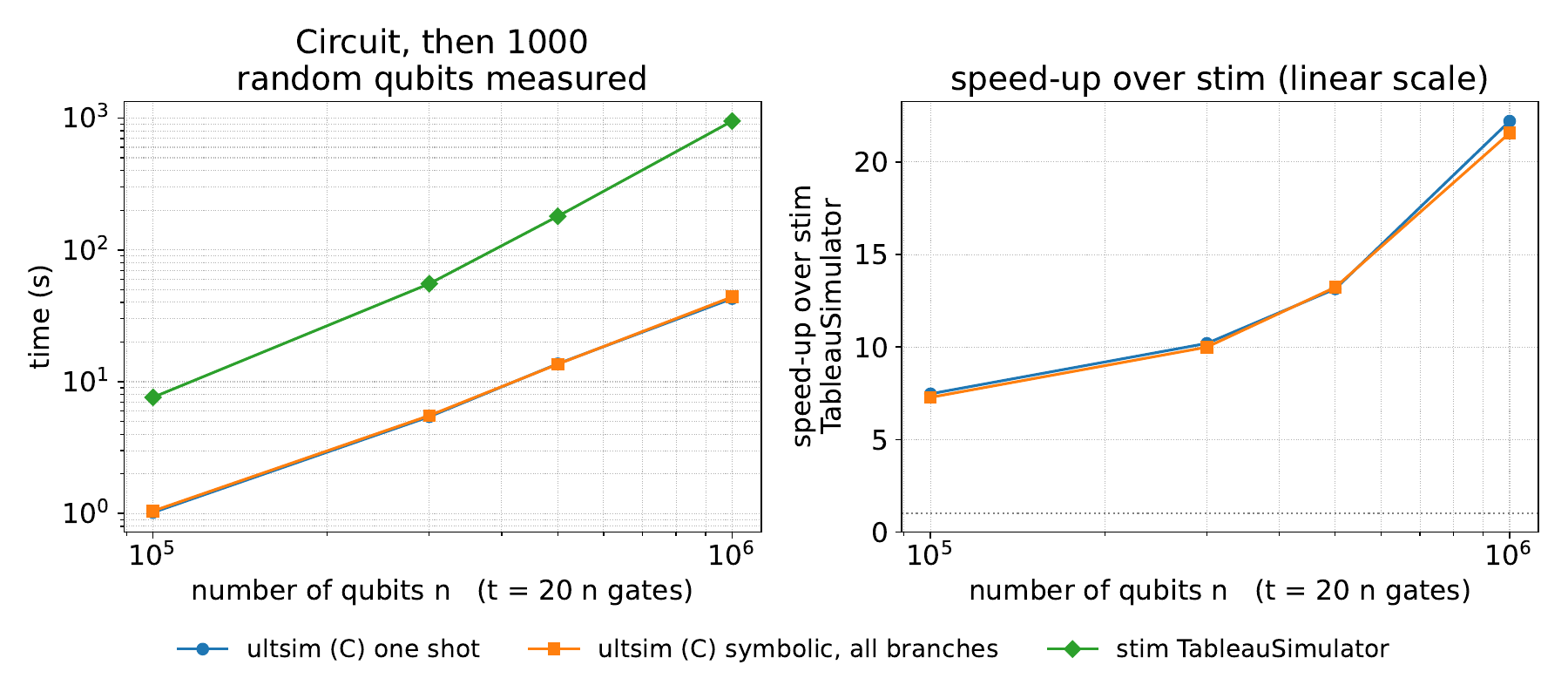}{1.0}\caption{Random circuit ($20n$ gates), then 1000 random qubits measured. Top: laptop. Bottom: cluster node. Left: time. Right: speed-up over \stim.}\label{fig:measure_k}\end{figure}

\paragraph{A thousand measurements at large $n$.}
Table~\ref{tab:measure_k} and Figure~\ref{fig:measure_k} time the random circuit followed by $1000$ measurements of random qubits. On the laptop and on the cluster node these are few enough that their time can be separated from that of the gates by comparison with Table~\ref{tab:tableau}. On the laptop the margin is $11$ to $16\times$. On the cluster node it is $7.5\times$ at $10^5$ qubits and $22\times$ at $10^6$, where the configuration is $500$\,GB. There a random measurement costs \stim\ about $0.6$\,s, a pass over the transposed table, and \ultsim\ about $6$\,ms, a hundred times less, since on this shallow state a collapse touches few columns. The second machine takes this to $1.2\times10^6$ qubits, a $720$\,GB configuration, in $282$\,s against $3308$\,s for \stim, $12\times$. On that machine the configuration lies partly on remote memory, and the time of the gates differs between this run and that of Table~\ref{tab:tableau} by more than the measurements take.

\begin{table}[htbp]\centering
\caption{Random circuit ($20n$ gates), then 1000 random qubits measured. Times in ms (s where marked). At $1.2\times10^6$ qubits the $720$\,GB configuration exceeds the memory of one socket of the second machine, so every method there runs partly on remote memory.}\label{tab:measure_k}
\begin{adjustbox}{max width=\linewidth}
\begin{tabular*}{\linewidth}{@{\extracolsep{\fill}}rrrr@{}}
\toprule
$n$ & ultsim, one shot & ultsim, symbolic & stim \\
\midrule
\multicolumn{4}{l}{\emph{laptop, 4 threads}} \\
3000 & 5.96 & 6.38 & 66.5 \\
10000 & 32.8 & 33.1 & 541 \\
20000 & 135 & 137 & 1.57\,s \\
\midrule
\multicolumn{4}{l}{\emph{cluster node, 120 threads}} \\
100000 & 1.02\,s & 1.05\,s & 7.61\,s \\
300000 & 5.43\,s & 5.54\,s & 55.3\,s \\
500000 & 13.7\,s & 13.6\,s & 180\,s \\
1000000 & 42.7\,s & 44\,s & 949\,s \\
\midrule
\multicolumn{4}{l}{\emph{second machine, 64 threads}} \\
1200000 & 282\,s & 279\,s & 3308\,s \\
\bottomrule
\end{tabular*}
\end{adjustbox}

\end{table}

\paragraph{Fully scrambled states.}
Table~\ref{tab:scrambled} times every qubit measured after $200n$ gates. Here every collapse changes about half of the columns, so a pass of 64 collapses skips none. On the laptop \ultsim\ measures the $10^4$-qubit state in $2.0$\,s against $11.8$\,s for \stim, $6\times$, and is $4$ to $4.5\times$ ahead from $1000$ to $6000$ qubits. On the cluster node the margin is $150\times$ at $10^5$ qubits, $80$\,s against $3.4$\,hours, and grows with $n$, because the wider the table, the more of the 120 threads the collapse pass uses. At $5\times10^5$ qubits \ultsim\ takes $2.4$\,hours where \stim's extrapolation is $16$\,days.

\begin{table}[htbp]\centering
\caption{Fully scrambled state ($200n$ gates), then every qubit measured. Times in ms (s, h and d where marked).}\label{tab:scrambled}
\begin{adjustbox}{max width=\linewidth}
\begin{tabular*}{\linewidth}{@{\extracolsep{\fill}}rrrr@{}}
\toprule
$n$ & ultsim, one shot & ultsim, symbolic & stim \\
\midrule
\multicolumn{4}{l}{\emph{laptop, 4 threads}} \\
300 & 1.59 & 1.73 & 2.5 \\
1000 & 8.4 & 9.07 & 35.1 \\
3000 & 84.8 & 94.4 & 339 \\
6000 & 485 & 555 & 2.18\,s \\
10000 & 2.01\,s & 2.49\,s & 11.8\,s \\
\midrule
\multicolumn{4}{l}{\emph{cluster node, 120 threads}} \\
1000 & 5.54 & 5.83 & 19.6 \\
3000 & 26.7 & 29.8 & 267 \\
10000 & 406 & 459 & 14.9\,s \\
30000 & 4.26\,s & 4.87\,s & 355\,s \\
100000 & 80.2\,s & 98.5\,s & 3.4\,h \\
300000 & 1873\,s & 2263\,s & (3.5\,d) \\
500000 & 2.4\,h & 2.9\,h & (16\,d) \\
\bottomrule
\end{tabular*}
\end{adjustbox}

\end{table}

\begin{figure}[htbp]\centering\benchfig{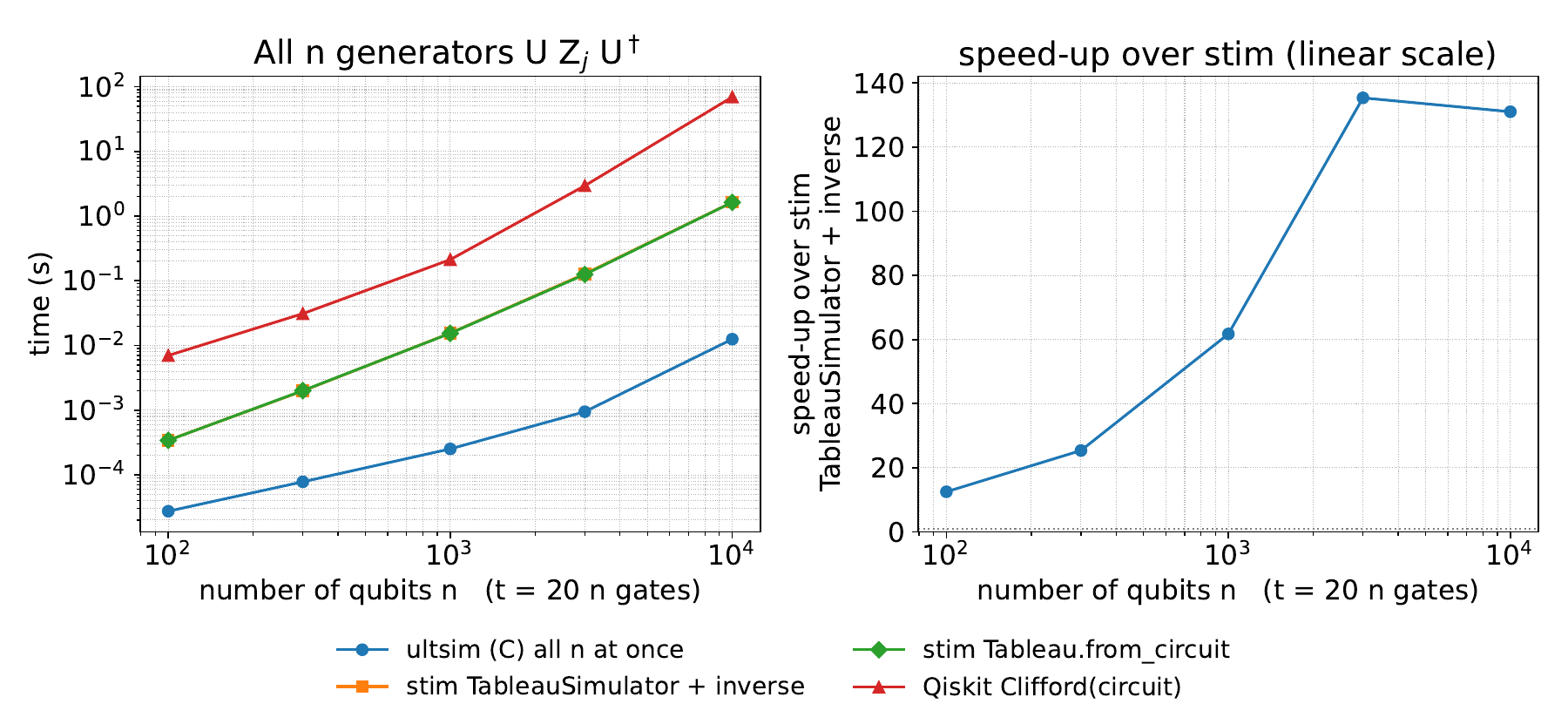}{1.0}\\[1mm]\benchfig{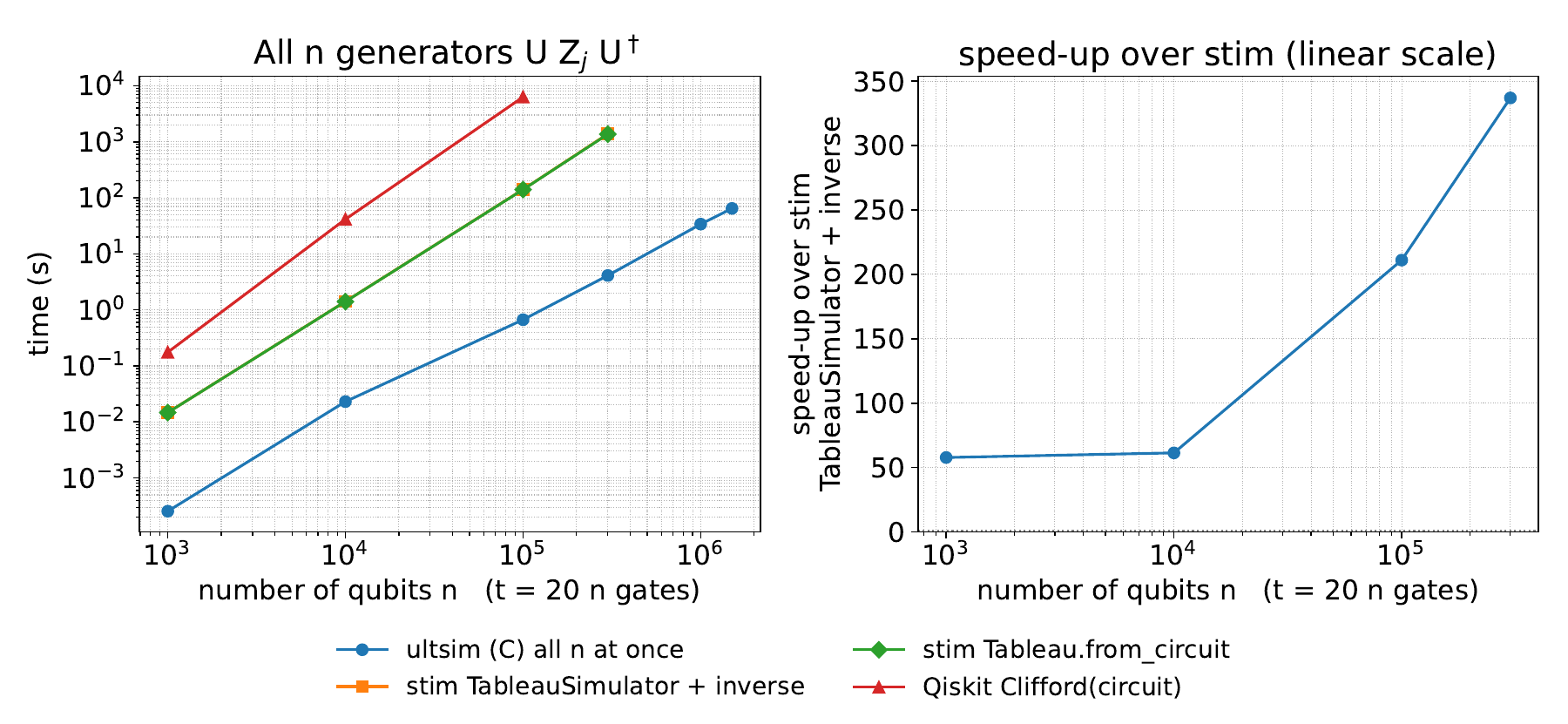}{1.0}\caption{All $n$ generators $UZ_jU^\dagger$ after the random circuit ($20n$ gates). Top: laptop. Bottom: cluster node. Left: time. Right: speed-up over \stim's simulator followed by the inversion of its tableau.}\label{fig:generators}\end{figure}

\paragraph{All stabilizer generators.}
Table~\ref{tab:generators} and Figure~\ref{fig:generators} time the $n$ rows $UZ_jU^\dagger$ propagated at once (Section~\ref{sec:rows}) against \stim\ building the tableau (\texttt{Tableau.from\_circuit}, or the simulator followed by the inversion of its tableau) and against Qiskit's \texttt{Clifford}. \stim\ has no operation that propagates chosen strings together, so it is timed on building the full tableau. The margin is $131\times$ at $10^4$ qubits on the laptop, and on the cluster node $332\times$ at $3\times10^5$ qubits against the faster of the two, $4.1$\,s against $23$\,minutes. There the $10^6$ generators of a $10^6$-qubit state, $250$\,GB of rows, take $34$\,s, where \stim's construction extrapolates to $4.6$\,hours, and $1.5\times10^6$ generators, $563$\,GB, take $65$\,s.

\begin{table}[htbp]\centering
\caption{All $n$ generators $UZ_jU^\dagger$ after the random circuit ($20n$ gates). Times in ms (s and h where marked).}\label{tab:generators}
\begin{adjustbox}{max width=\linewidth}
\begin{tabular*}{\linewidth}{@{\extracolsep{\fill}}rrrrr@{}}
\toprule
$n$ & ultsim & stim (simulator) & stim (Tableau) & Qiskit Clifford \\
\midrule
\multicolumn{5}{l}{\emph{laptop, 4 threads}} \\
100 & 0.0274 & 0.343 & 0.341 & 7 \\
300 & 0.0781 & 1.98 & 2 & 31.1 \\
1000 & 0.252 & 15.6 & 15.4 & 213 \\
3000 & 0.947 & 128 & 125 & 2.95\,s \\
10000 & 12.5 & 1.64\,s & 1.64\,s & 69.4\,s \\
\midrule
\multicolumn{5}{l}{\emph{cluster node, 120 threads}} \\
1000 & 0.255 & 14.7 & 14.7 & 175 \\
10000 & 23 & 1.41\,s & 1.4\,s & 41.4\,s \\
100000 & 667 & 141\,s & 140\,s & 1.7\,h \\
300000 & 4.1\,s & 1383\,s & 1363\,s & -- \\
1000000 & 33.9\,s & mem. & (4.6\,h) & -- \\
1500000 & 64.6\,s & mem. & mem. & -- \\
\bottomrule
\end{tabular*}
\end{adjustbox}

\end{table}

\begin{figure}[htbp]\centering\benchfig{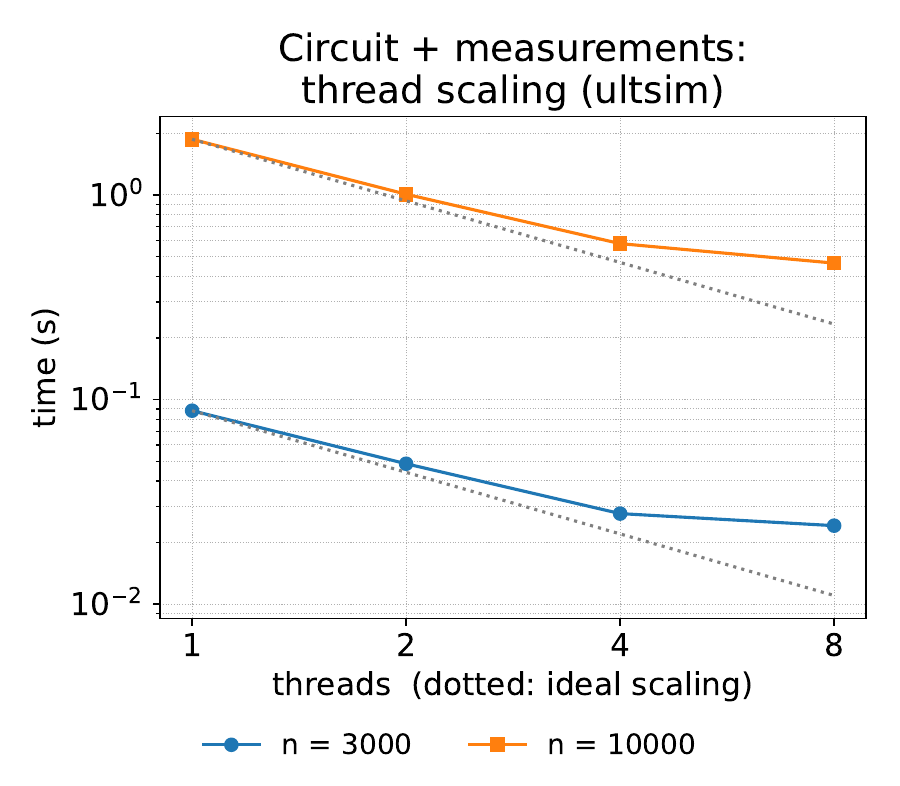}{0.49}\hfill\benchfig{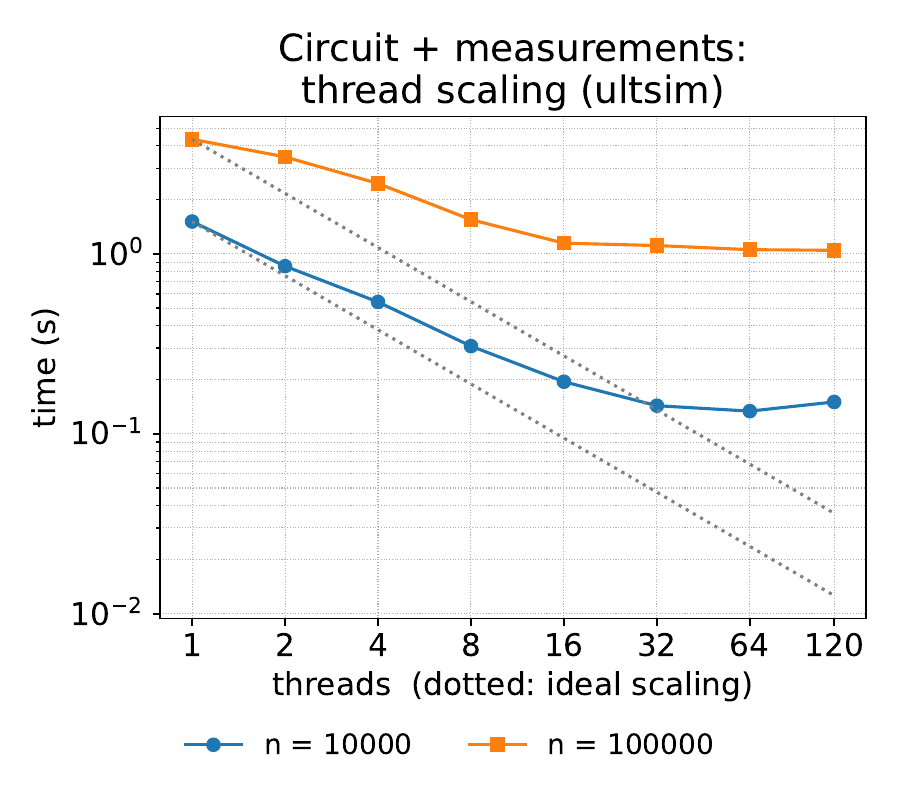}{0.49}\caption{Thread scaling of \ultsim\ on the random circuit followed by the measurement of every qubit (only $2000$ qubits measured at $n=10^5$): time against the number of threads. Left: laptop. Right: cluster node. Dotted lines are ideal scaling.}\label{fig:threads}\end{figure}

\paragraph{Threads.}
Table~\ref{tab:threads} and Figure~\ref{fig:threads} show the circuit with every qubit measured on $1,2,4,\dots$ threads. The collapse pass scales with the cores. The gate pass gains less from threads, because for every gate the counts of all threads have to be added up (Section~\ref{sec:scalars}), and this work grows with their number. On the laptop four threads give $3.2\times$ at $10^4$ qubits. On the cluster node the circuit at $n=10^4$ scales to $11\times$ on 64 threads and gains nothing from the second hardware thread of each core. At $n=10^5$ with $2000$ measurements, where the gate pass is the larger share, it scales to $4\times$.

\begin{table}[htbp]\centering
\caption{Thread scaling of \ultsim\ on the random circuit followed by the measurement of every qubit (only $2000$ qubits measured at $n=10^5$). Times in ms (s where marked), with the speed-up over one thread in parentheses. Entries above $3000$ qubits are single timings, not minima of several, hence above the times of Table~\ref{tab:measure}.}\label{tab:threads}
\begin{adjustbox}{max width=\linewidth}
\begin{tabular*}{\linewidth}{@{\extracolsep{\fill}}rrrrr@{}}
\toprule
threads & \makecell[r]{laptop,\\$n=3000$} & \makecell[r]{laptop,\\$n=10000$} & \makecell[r]{cluster node,\\$n=10000$} & \makecell[r]{cluster node,\\$n=100000$} \\
\midrule
1 & 88.2 (1.0$\times$) & 1.87\,s (1.0$\times$) & 1.52\,s (1.0$\times$) & 4.34\,s (1.0$\times$) \\
2 & 48.5 (1.8$\times$) & 1.01\,s (1.9$\times$) & 856 (1.8$\times$) & 3.47\,s (1.3$\times$) \\
4 & 27.7 (3.2$\times$) & 578 (3.2$\times$) & 541 (2.8$\times$) & 2.46\,s (1.8$\times$) \\
8 & 24.2 (3.6$\times$) & 464 (4.0$\times$) & 307 (4.9$\times$) & 1.55\,s (2.8$\times$) \\
16 & -- & -- & 195 (7.8$\times$) & 1.15\,s (3.8$\times$) \\
32 & -- & -- & 143 (10.6$\times$) & 1.11\,s (3.9$\times$) \\
64 & -- & -- & 134 (11.3$\times$) & 1.06\,s (4.1$\times$) \\
120 & -- & -- & 150 (10.1$\times$) & 1.05\,s (4.1$\times$) \\
\bottomrule
\end{tabular*}
\end{adjustbox}

\end{table}

\begin{figure}[htbp]\centering\benchfig{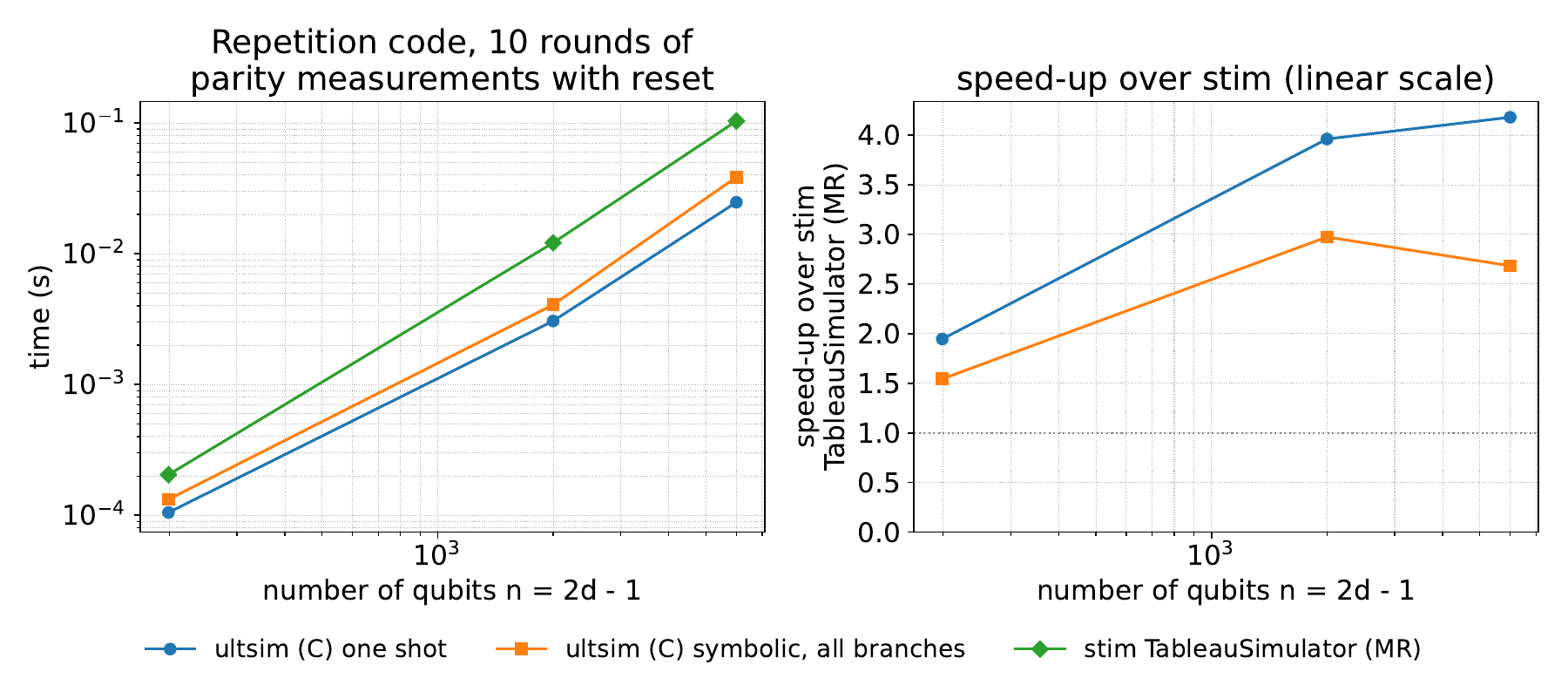}{1.0}\\[1mm]\benchfig{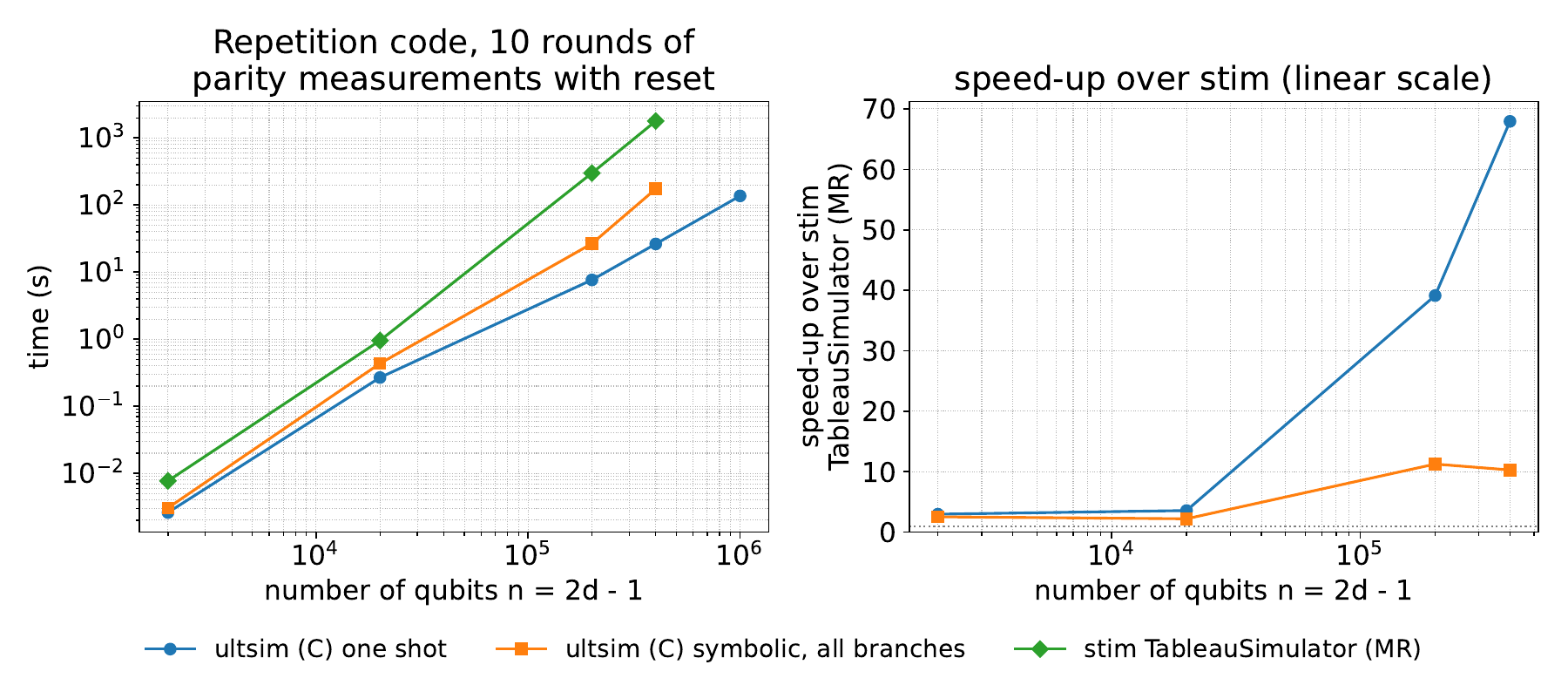}{1.0}\caption{Repetition-code memory, 10 rounds with reset. Top: laptop. Bottom: cluster node. Left: time. Right: speed-up over \stim.}\label{fig:qec}\end{figure}

\paragraph{Repetition code.}
Table~\ref{tab:qec} and Figure~\ref{fig:qec} time the repetition-code memory, where almost all measurements are deterministic (rule M1) and the collapses of the first round are sparse. Both simulators take a deterministic measurement in time linear in $n$, one scan of a column against one scan of a row, and \stim\ fuses a layer of measurements with reset into one instruction. The margin comes from the random outcomes of the first round and of the data readout. Their pivot rows are sparse, so a collapse changes few columns, and each of them in few words (Section~\ref{sec:batch}). \stim's collapse is a pass over the transposed table. On the laptop the margin is $1.9\times$ at $d=100$ and about $4\times$ from $d=1000$ on. On the cluster node it grows with the distance, from $3\times$ at $d=1000$ to $68\times$ at $d=2\times10^5$. At $d=5\times10^5$, a configuration of $10^6$ qubits, \ultsim\ takes $137$\,s where \stim's extrapolation is $5.3$\,hours.

\begin{table}[htbp]\centering
\caption{Repetition-code memory, 10 rounds of parity measurements with reset ($n=2d-1$ qubits). Times in ms (s and h where marked).}\label{tab:qec}
\begin{adjustbox}{max width=\linewidth}
\begin{tabular*}{\linewidth}{@{\extracolsep{\fill}}rrrr@{}}
\toprule
$n$ & ultsim, one shot & ultsim, symbolic & stim \\
\midrule
\multicolumn{4}{l}{\emph{laptop, 4 threads}} \\
199 & 0.105 & 0.132 & 0.204 \\
1999 & 3.06 & 4.08 & 12.1 \\
5999 & 24.8 & 38.6 & 104 \\
\midrule
\multicolumn{4}{l}{\emph{cluster node, 120 threads}} \\
1999 & 2.61 & 3.06 & 7.72 \\
19999 & 268 & 434 & 955 \\
199999 & 7.66\,s & 26.6\,s & 300\,s \\
399999 & 26.3\,s & 174\,s & 1787\,s \\
999999 & 137\,s & mem. & (5.3\,h) \\
\bottomrule
\end{tabular*}
\end{adjustbox}

\end{table}

\begin{figure}[htbp]\centering\benchfig{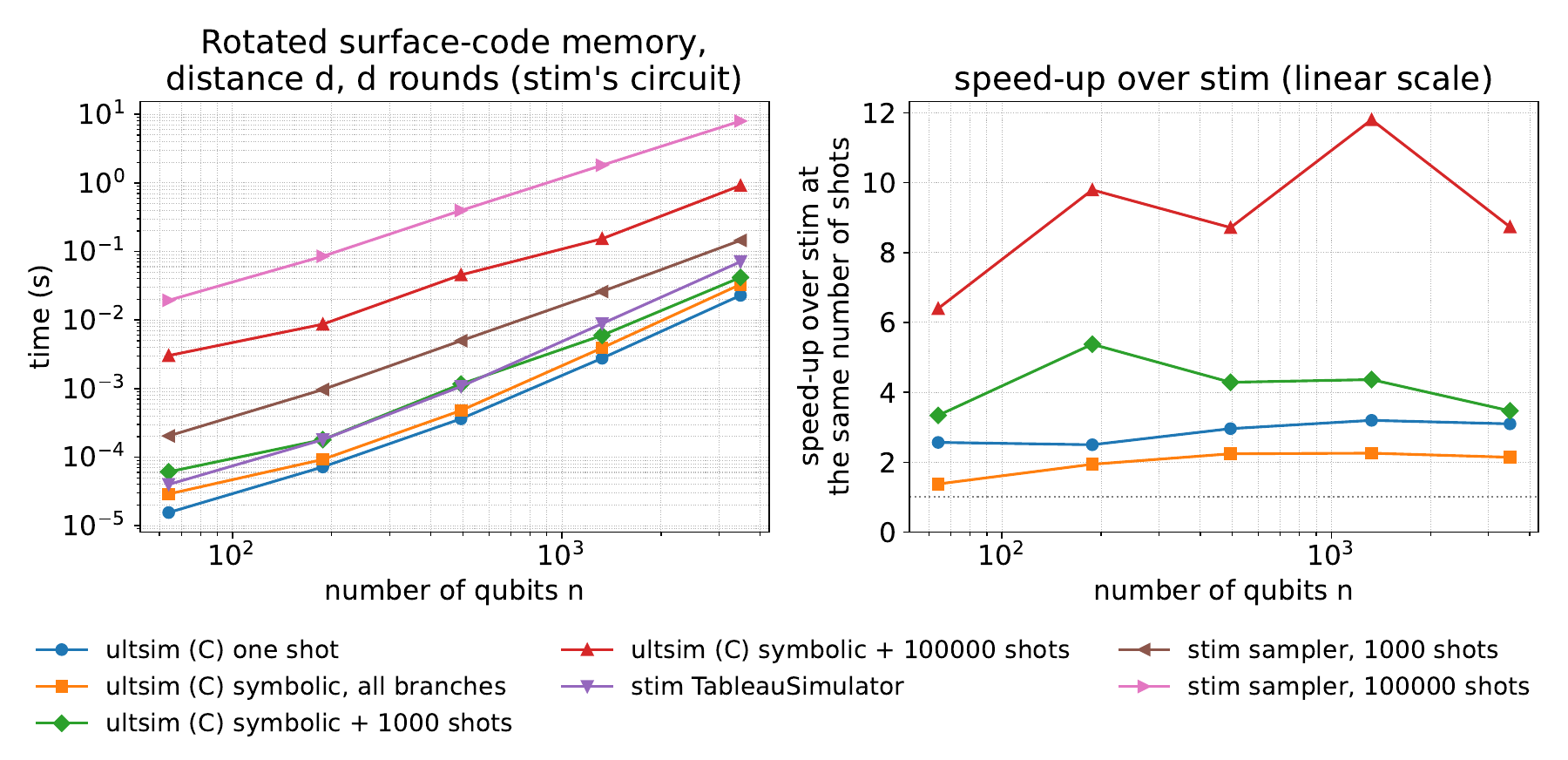}{1.0}\caption{Surface-code memory at distance $d$, $d$ rounds, laptop, against the number of qubit indices $n=(d+1)(2d+1)-2$. Left: time. Right: speed-up over \stim\ at the same number of shots.}\label{fig:surface}\end{figure}

\paragraph{\stim's surface-code memory.}
Table~\ref{tab:surface} and Figure~\ref{fig:surface} time the distance-$d$ memory, which has $2d^2-1$ qubits and $d$ rounds of $d^2-1$ stabilizer measurements with reset, almost all of them deterministic (rule M1). The collapses of the $d^2-1$ random outcomes, in the first round and in the final data readout, change few columns, and each in few words. For one shot \ultsim\ is ahead at every distance. On the laptop the margin is $2.5$ to $2.6\times$ up to $d=9$ and about $3\times$ from $d=15$ on, where the gates take most of the time for both and the gap is that of the gate pass. On the cluster node it is $1.4$ to $2.9\times$ up to $d=301$, growing with the distance.

The symbolic run, used for many shots, costs about half as much again as the concrete one, $33$ against $23$\,ms at $d=41$, since every column also carries its symbolic part over the $d^2-1$ symbols. Against the frame sampler, the symbolic run with its shots is ahead at every distance it reaches. On the laptop the margin is $3.3$ to $5.4\times$ with $1000$ shots and $6$ to $12\times$ with $10^5$ shots. On the cluster node it is $1.4$ to $6\times$ with $1000$ shots up to $d=201$. The frame sampler runs all $t$ gates of the circuit again for every batch of shots. A shot from the record adds, for each deterministic outcome, the few symbols of its row. Each further $1000$ shots cost \ultsim\ $9$\,ms and \stim\ $80$\,ms at $d=41$ on the laptop, so the margin grows with the number of shots. At $d=301$ the record of the symbolic run, $d^3$ outcomes over $d^2$ symbols, exceeds the memory.

\begin{table}[htbp]\centering
\caption{Rotated surface-code memory (\stim's circuit), distance $d$ with $d$ rounds, $d=5$ to $41$ on the laptop and $25$ to $301$ on the cluster node. The circuit has $n=(d+1)(2d+1)-2$ qubit indices, of which $2d^2-1$ are in use, and both simulators allocate all $n$. Times in ms (s where marked). Columns with the same number of shots are compared with each other, and each column is a separate timing.}\label{tab:surface}
\begin{adjustbox}{max width=\linewidth}
\begin{tabular*}{\linewidth}{@{\extracolsep{\fill}}rrrrrrr@{}}
\toprule
$n$ & \makecell[r]{ultsim,\\{}one shot} & \makecell[r]{ultsim,\\{}symbolic +\\{}1000 shots} & \makecell[r]{ultsim,\\{}symbolic +\\{}$10^5$ shots} & stim & \makecell[r]{stim sampler,\\{}1000 shots} & \makecell[r]{stim sampler,\\{}$10^5$ shots} \\
\midrule
\multicolumn{7}{l}{\emph{laptop, 4 threads}} \\
64 & 0.0156 & 0.0611 & 3.03 & 0.04 & 0.204 & 19.4 \\
188 & 0.072 & 0.18 & 8.7 & 0.18 & 0.969 & 85.2 \\
494 & 0.363 & 1.16 & 45.5 & 1.08 & 4.99 & 397 \\
1324 & 2.77 & 5.98 & 153 & 8.87 & 26.1 & 1.81\,s \\
3484 & 22.9 & 41.9 & 915 & 71 & 145 & 7.99\,s \\
\midrule
\multicolumn{7}{l}{\emph{cluster node, 120 threads}} \\
1324 & 3.38 & 4.76 & -- & 4.85 & 29.3 & -- \\
3484 & 22.5 & 31.6 & -- & 38.7 & 194 & -- \\
7624 & 206 & 392 & -- & 363 & 795 & -- \\
13364 & 1.29\,s & 1.76\,s & -- & 1.85\,s & 3.35\,s & -- \\
20704 & 3.15\,s & 5.13\,s & -- & 5.36\,s & 8.38\,s & -- \\
46054 & 17.9\,s & 30.8\,s & -- & 34.4\,s & 43.2\,s & -- \\
81404 & 51.9\,s & 96.4\,s & -- & 128\,s & 203\,s & -- \\
182104 & 273\,s & mem. & -- & 800\,s & 942\,s & -- \\
\bottomrule
\end{tabular*}
\end{adjustbox}

\end{table}

\begin{figure}[htbp]\centering\benchfig{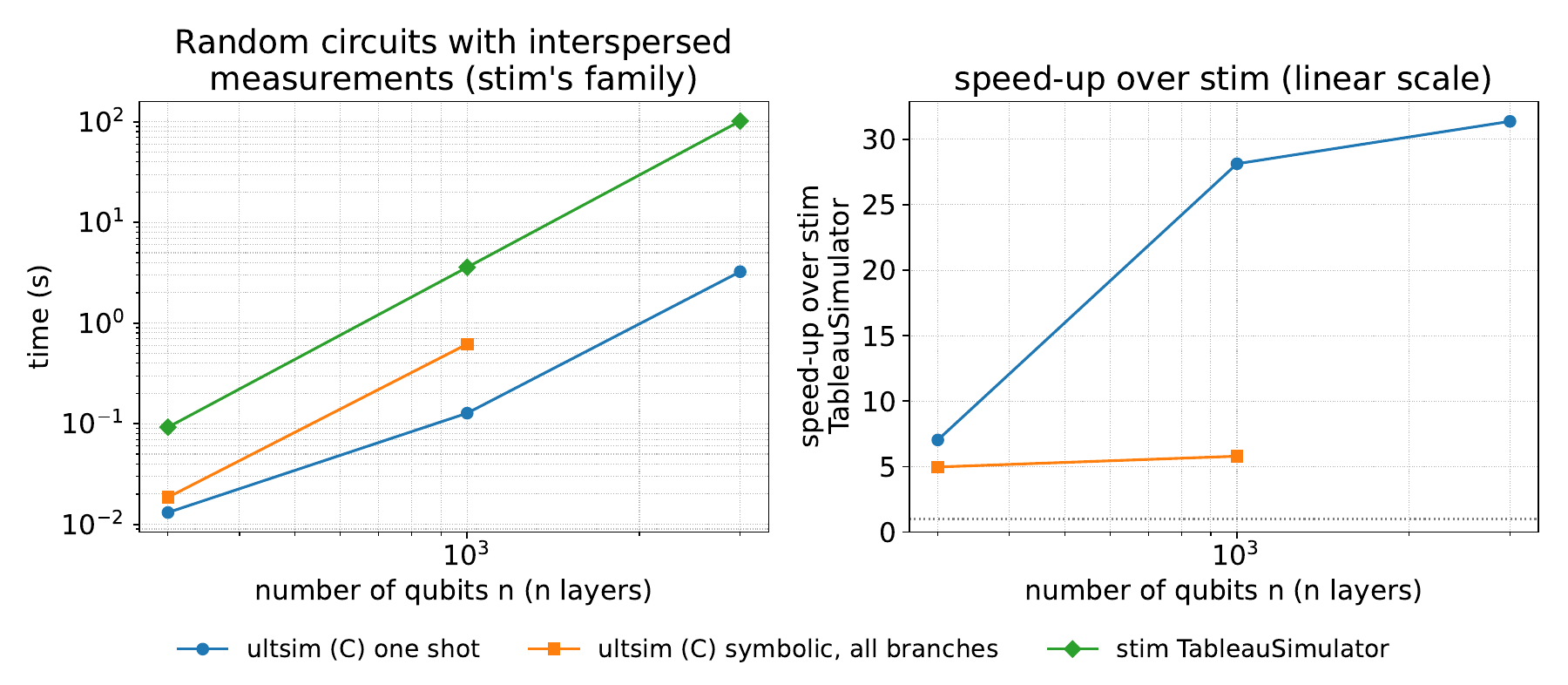}{1.0}\caption{The \stim\ paper's random circuits, laptop. Left: time. Right: speed-up over \stim.}\label{fig:random_stim}\end{figure}

\paragraph{\stim's random circuits.}
Table~\ref{tab:random_stim} and Figure~\ref{fig:random_stim} time the \stim\ paper's random circuits, $n^2/20+n$ measurements in all, nearly all of them random outcomes on fully scrambled columns. At $n=1000$ the circuit has $1.27$ million gates and $51\,000$ measurements. On the laptop one concrete run of \ultsim\ is $7\times$ faster than \stim\ at $n=300$, $28\times$ at $n=1000$ and $31\times$ at $n=3000$ ($3.2$\,s against $102$\,s), as the batching of Section~\ref{sec:batch} keeps the collapses compute-bound. On the cluster node, at $10^4$ qubits with five million measurements, \ultsim\ takes seven minutes against $2.3$\,hours for \stim, $20\times$. At $3\times10^4$ qubits, over a billion gates, it takes two hours where \stim's extrapolation is a week. In this family the symbols become expensive: with most outcomes random, the symbolic parts $\hat\tau$ are hundreds of words wide and every gate carries them, so the symbolic run is nearly five times the concrete one at $n=1000$. The record exceeds the memory at $n=3000$ on the laptop and at $10^4$ qubits on the cluster node. For this family one concrete run per shot is the faster method, and it is the one compared above.

\begin{table}[htbp]\centering
\caption{Random circuits with measurements in every layer (the \stim\ paper's family): $n$ layers, $n^2/20$ measurements in the circuit and $n$ at the end. Times in ms (s, h and d where marked).}\label{tab:random_stim}
\begin{adjustbox}{max width=\linewidth}
\begin{tabular*}{\linewidth}{@{\extracolsep{\fill}}rrrr@{}}
\toprule
$n$ & ultsim, one shot & ultsim, symbolic & stim \\
\midrule
\multicolumn{4}{l}{\emph{laptop, 4 threads}} \\
300 & 13.1 & 18.6 & 92.4 \\
1000 & 127 & 619 & 3.58\,s \\
3000 & 3.24\,s & mem. & 102\,s \\
\midrule
\multicolumn{4}{l}{\emph{cluster node, 120 threads}} \\
3000 & 3.14\,s & 53\,s & 47.3\,s \\
10000 & 403\,s & mem. & 2.3\,h \\
30000 & 2.1\,h & mem. & (7.6\,d) \\
\bottomrule
\end{tabular*}
\end{adjustbox}

\end{table}

\paragraph{Speed-ups at the largest sizes.}
Table~\ref{tab:speedups_server} collects, for the cluster node, the speed-up over each reference at the largest size that both finished.

\begin{table}[htbp]\centering
\caption{Speed-up of the fastest \ultsim\ variant over each reference at the largest size that both finished, cluster node. Times in ms (s where marked).}\label{tab:speedups_server}
\begin{adjustbox}{max width=\linewidth}
\begin{tabular}{llrrr}
\toprule
task & reference & $n$ & \ultsim\ (fastest variant) & speed-up \\
\midrule
one Pauli string & stim & 10000000 & 363 & 20.2$\times$ \\
one Pauli string & Qiskit evolve & 100000 & 3.24 & 1865$\times$ \\
gates alone & stim & 1000000 & 36.4\,s & 9.2$\times$ \\
gates alone & Qiskit Clifford & 100000 & 931 & 7041$\times$ \\
every qubit measured & stim & 100000 & 20.6\,s & 386$\times$ \\
every qubit measured & Qiskit Aer & 30000 & 1.54\,s & 1713$\times$ \\
every qubit measured & Qiskit StabilizerState & 1000 & 2.61 & 661906$\times$ \\
1000 qubits measured & stim & 1000000 & 42.7\,s & 22.2$\times$ \\
scrambled state & stim & 100000 & 80.2\,s & 150$\times$ \\
all $n$ generators & stim (simulator) & 300000 & 4.1\,s & 337$\times$ \\
all $n$ generators & stim (Tableau) & 300000 & 4.1\,s & 332$\times$ \\
all $n$ generators & Qiskit Clifford & 100000 & 667 & 9417$\times$ \\
repetition code & stim & 399999 & 26.3\,s & 67.9$\times$ \\
surface code & stim & 182104 & 273\,s & 2.9$\times$ \\
surface code & stim sampler, 1000 shots & 81404 & 96.4\,s & 2.1$\times$ \\
\stim's random circuits & stim & 10000 & 403\,s & 20.1$\times$ \\
\bottomrule
\end{tabular}
\end{adjustbox}

\end{table}

\paragraph{Where the margins are small.}
Circuits of about a hundred qubits run in tens of microseconds. There \ultsim\ is $1.4\times$ ahead on the measurement of every qubit at $n=100$ and $3.3\times$ on the shots of the smallest surface code. On gates alone, on the repetition code and on one shot of the surface code it is $1.4$ to $2.6\times$ ahead at that size. At this size the kernels, written for wide tables, pay a fixed cost per operation that shows when a column is a few words.

\paragraph{The million-qubit states and the long strings.}
Table~\ref{tab:large} lists the largest runs. A $10^6$-qubit random circuit followed by the measurement of every qubit, a $500$\,GB configuration, took five hours on the cluster node, with about $90\%$ of the outcomes random. \stim's pass over the gates alone took minutes, and its measurements extrapolate to months. The fully scrambled $10^6$-qubit state, where every outcome is random, took three days on the second machine, less than one percent of it for the gates. One core of the second machine carried a Pauli string through $2\times10^{12}$ gates generated on the fly, in six hours on $10^9$ qubits and in $33$ hours on $10^{11}$ qubits.

\begin{table}[htbp]\centering
\caption{The largest runs, with the gates of the strings generated on the fly. For the measured states \stim\ was timed on the gates alone, on another random circuit of the same size, so these times differ from those of Table~\ref{tab:tableau}.}\label{tab:large}
\small
\begin{adjustbox}{max width=\linewidth}
\begin{tabular}{@{}p{7.2cm}lp{3.2cm}@{}}
\toprule
run & \ultsim & \stim \\
\midrule
$10^6$ qubits, $2\times10^7$ gates, every qubit measured, cluster node & 5.0\,h & gates alone 270\,s \\
\addlinespace
$10^6$ qubits fully scrambled ($2\times10^8$ gates), every qubit measured, second machine & 75.4\,h & gates alone 3982\,s \\
\addlinespace
one string, $10^9$ qubits, $2\times10^{12}$ gates, one core of the second machine & 6.0\,h (10.8\,ns per gate) & -- \\
\addlinespace
one string, $10^{11}$ qubits, $2\times10^{12}$ gates, one core of the second machine & 32.5\,h (58\,ns per gate) & -- \\
\bottomrule
\end{tabular}
\end{adjustbox}
\end{table}

\FloatBarrier
\section{Resources and scaling}\label{sec:resources}
The sizes that \ultsim\ reaches are set by the memory of a configuration and by the time of its measurements. A configuration is $2n\times 2n$ bits, $n^2/2$ bytes, for \ultsim\ as for \stim: $5$\,GB at $n=10^5$ and $500$\,GB at $n=10^6$. The symbolic parts add $(2n+m)\,m_{\mathrm{rand}}/8$ bytes for $m$ measurements of which $m_{\mathrm{rand}}$ are random. \ultsim\ reserves up to twice that, because it doubles the width of the symbolic parts when they are full, and it copies the record once more when shots are drawn from it. A gate moves $\mathcal{O}(n)$ bytes of column data and a random measurement $\mathcal{O}(n^2)$, and measuring every qubit of a fully scrambled $n$-qubit state costs $n^3/32$ word operations. On the shallow random circuits of the benchmark \ultsim's pass skips most columns (Lemma~\ref{lem:pivotbits}), a saving \stim's transposed pass does not have, so the runs of Tables~\ref{tab:measure} and~\ref{tab:large} need far fewer operations than that count. On a fully scrambled state the full count applies, and the $10^6$-qubit state of Table~\ref{tab:large} is measured in three days.

A single Pauli string needs no configuration. With the gates generated on the fly from a seed, the only memory is the string, one byte per qubit. Up to $10^7$ qubits the string sits in cache and a circuit of $20$ gates per qubit is rewritten in under a second (Table~\ref{tab:pauli}). A $10^9$-qubit string is a gigabyte, more than the cache, and every gate reads a random byte of it, at about $10$\,ns per gate. At $10^{11}$ qubits the string is $100$\,GB and a gate takes about $60$\,ns, the time of one random access. \stim\ cannot run these circuits: its qubit indices stop at $2^{24}$, and the $2\times10^{12}$ gates would be $24$\,TB of circuit in memory.

\section{Conclusion}
Once its rules are oriented, the Heisenberg fragment of the ZX-calculus is a canonical rewrite system, and it stays canonical with measurement, classical control and symbolic outcomes. One symbolic run returns the detectors of a circuit. The same rules, implemented literally, are a fast simulator. Every rule is local to one or two wires, so rules fire on 64 rows per machine word. The columns of a configuration are the adjoint diagrams, so the scalars can be kept with the rows or with the columns. When they are kept with the columns, a deterministic measurement is a read, a random one is a conjugation of each column on its own, and the collapses of 64 measurements are applied in one pass. On circuits with measurements \ultsim\ is up to $386$ times faster than \stim\ on a 120-thread server and up to $31$ times on a laptop. On circuits without measurements it is up to $332$ times faster, for the $n$ stabilizer generators of a state. It measures every qubit of a million-qubit state in five hours. The margins are smallest where \stim's design fits best, on the gate pass and on single shots of its surface-code circuits, and there \ultsim\ is still $1.4$ to $9$ times faster.

The rewrite system has no noise rule yet, so \ultsim\ does not sample noisy error-correction circuits. Two directions are open. One is the same kernels on a GPU, whose many cores suit the collapse pass. The other is to carry error symbols through the same rows as the outcome symbols. The detector error model of a noisy circuit, the list of its errors with the detectors each one flips, would then be a normal form of the rewrite system.

\section*{Code availability}
\ultsim\ is available at \url{https://github.com/aly-nasrallah/ultsim}, with the benchmark and the results behind every table.

\bibliographystyle{quantum}
\bibliography{refs}

\appendix

\section{Proofs for Sections~\texorpdfstring{\ref{sec:rules} and~\ref{sec:measurement}}{2 and 3}}\label{app:proofs}

\begin{proof}[Proof of Proposition~\ref{prop:normalforms}]
Suppose $D$ is a normal form and $\gamma(D)>0$. Choose an innermost conjugate pair $C$, $C^\dagger$ of $D$, one that encloses no other pair. Every wire in the support of $C$ carries, between $C$ and its partner, a word in $\{X,Y,Z\}$. If some such word has length at least $2$ then N1 or N2 applies and $D$ is not a normal form. Otherwise each wire in the support of $C$ carries exactly one Pauli box or none, so the boxes enclosed by the pair form a Pauli string $Q$ on the support of $C$. The scheme \eqref{eqn:rulescheme} gives a rule for every such string, as noted after Definition~\ref{def:heisrules}, so the rule indexed by $(C,Q)$ applies. Either way $D$ is not a normal form, a contradiction, and hence $\gamma(D)=0$. If some wire of $D$ carried two or more adjacent Pauli boxes then N1 or N2 would apply. Each wire therefore carries at most one of $X$, $Y$, $Z$, that is, exactly one of $\eye$, $X$, $Y$, $Z$ once the bare wire is read as $\eye$. If $D$ carried two or more scalars then N3 would apply, so $D$ carries a single scalar, whose label lies in $\{\pm1,\pm\imath\}$ by Definition~\ref{def:heisdiag}. Conversely no rule applies to a diagram of this form, since every left-hand side in Table~\ref{tab:rules} contains either a Clifford gate box, or two adjacent Pauli boxes on a wire, or two scalars.

For injectivity, let $D, D' \in \mathcal{N}$ with $[D]=[D']$, say $D = \lambda \bigotimes_{i=1}^n \sigma_i$ and $D' = \lambda' \bigotimes_{i=1}^n \sigma'_i$ with boxes $\sigma_i,\sigma'_i\in\{\eye,X,Y,Z\}$. The $4^n$ tensor products of $\eye$, $X$, $Y$ and $Z$ are orthonormal for the normalized Hilbert--Schmidt inner product $\langle A, B\rangle = 2^{-n}\tr(A^\dagger B)$ and are therefore linearly independent as $2^n\times 2^n$ matrices. Hence $[D]=[D']$ forces $\sigma_i = \sigma'_i$ for all $i$, and then $\lambda = \lambda'$. A diagram in $\mathcal{N}$ is determined by its scalar $\lambda$ and its boxes $\sigma_1,\dots,\sigma_n$, so $D = D'$.
\end{proof}

\begin{proof}[Proof of Proposition~\ref{prop:meas-correct}]
(i) Since $\mathcal{D}$ is proper, the classes of the rows form a symplectic basis of $\mathcal{P}_n$ modulo phases, so we may write $Z_a = \lambda \prod_i [D^{x}_i]^{u_i}[D^{z}_i]^{v_i}$ for unique $u_i, v_i \in \{0,1\}$ and some $\lambda\in\{\pm1,\pm\imath\}$. Properness gives $\varepsilon(Z_a, D^{z}_j) = u_j$, because among the rows only $D^{x}_j$ fails to commute with $D^{z}_j$. The hypothesis $\mathcal{A}=\emptyset$ therefore forces $u_j = 0$ for all $j$, so $Z_a = \lambda\prod_i [D^{z}_i]^{v_i}$. Both sides are Hermitian, and a product of commuting Hermitian Pauli strings is Hermitian, so $\lambda=\pm1$ and $Z_a$ lies in the stabilizer group up to sign. Properness likewise gives $\varepsilon(Z_a, D^{x}_j) = v_j$, so $\mathcal{B}=\{j : v_j = 1\}$ and the product $E$ formed in M1 equals $\pm Z_a$. Since $E$ stabilizes $\ket{\psi}$ we get $Z_a\ket{\psi}=(-1)^s\ket{\psi}$, the outcome is $s$ with certainty, and $\Pi^{(s)}_a \ket{\psi}=\ket{\psi}$.

(ii) Let $\Gamma=D^{z}_p$ be the pivot row, so $[\Gamma]$ anticommutes with $Z_a$. Then
\[
  \bra{\psi} Z_a \ket{\psi} = \bra{\psi} [\Gamma]^\dagger Z_a [\Gamma] \ket{\psi} = - \bra{\psi} Z_a \ket{\psi} = 0,
\]
using $[\Gamma]\ket{\psi}=\ket{\psi}$ and $[\Gamma]^\dagger Z_a [\Gamma] = -Z_a$, so both outcomes have probability $\frac{1}{2}$. Step 1 of M2 replaces each stabilizer row anticommuting with $Z_a$, other than the pivot row, by its product with $\Gamma$. The product of two elements anticommuting with $Z_a$ commutes with it, so afterwards $D^{z}_i$ commutes with $Z_a$ for all $i \neq p$. The group generated by all $n$ stabilizer rows is unchanged, since multiplying one generator by another is a change of generating set. Step 2 does the same for the destabilizer rows, so that afterwards $D^{x}_j$ commutes with $Z_a$ for all $j\neq p$. Step 3 replaces the pivot row by $(-1)^s Z_a$ and moves the old pivot row $\Gamma$ to $D^{x}_p$. The new stabilizer rows generate an abelian group that does not contain $-\eye$, has $n$ independent generators and stabilizes $\Pi^{(s)}_a\ket{\psi}$, which is the state represented. Every row written by steps 1 and 2 is a product of two commuting Hermitian rows and is therefore Hermitian, except $D^{x}_p$ when $p\in\mathcal{B}$, which step 3 overwrites. Since $\Gamma$ commutes with every row except the old $D^{x}_p$, multiplying by $\Gamma$ changes no commutation index among the other rows, and $\Gamma$ commutes with each of them. The new $D^{x}_p=\Gamma$ anticommutes with the new $D^{z}_p = (-1)^sZ_a$, so properness is restored.
\end{proof}

\begin{proof}[Proof of Proposition~\ref{prop:meas-confluence}]
Let $|w|$ be the length of the remaining circuit, and put $\nu(\mathcal{D},w) = \bigl(|w|,\ \sum_{\text{rows}}\mu\bigr) \in \mathbb{N}\times\mathbb{N}$, with pairs compared first by $|w|$ and then by $\sum_{\text{rows}}\mu$. This lexicographic order has no infinite strictly decreasing sequence. An (R)-step leaves $|w|$ fixed and strictly decreases $\sum_{\text{rows}}\mu$ by Proposition~\ref{prop:strong-termination}. Each of (G), (M) and (P) strictly decreases $|w|$. Hence $\mathcal{R}_{\mathrm{H}}^{\mathrm{M}}$ strongly terminates.

Consider a state $(\mathcal{D},w)$. If $\mathcal{D}$ is not reduced, only (R)-steps apply, because (G), (M) and (P) require $\mathcal{D}$ to be reduced. The rows are disjoint sub-diagrams, so by Theorem~\ref{thm:canonical} every maximal sequence of (R)-steps ends at the same reduced configuration, in which every row is replaced by its normal form. If $\mathcal{D}$ is reduced, no (R)-step applies and exactly one of (G), (M) and (P) does, the one named by the first letter of $w$. That step is deterministic once $s$ is fixed. For (M) the sets $\mathcal{A}$ and $\mathcal{B}$ are determined by Lemma~\ref{lem:commtest} and the pivot is fixed as $p=\min\mathcal{A}$. Within one application of M2 the only freedom is the order of the row updates of steps 1 and 2, and these commute. They read only the pivot row $\Gamma$, which is not modified until step 3, and they write to distinct rows. By induction on $|w|$, every maximal rewrite sequence compatible with $s$ therefore ends at the same final state. Two states reached from a common one both reduce to that final state, which is confluence.
\end{proof}

\begin{proof}[Proof of Theorem~\ref{theorem:gk}]
The initial configuration $\mathcal{D}_0$ is proper, and by Proposition~\ref{prop:proper} every subsequent configuration is. Correctness of the simulation, including the distribution of the outcomes, is Proposition~\ref{prop:meas-correct} for the measurements, and for the gates and the Pauli corrections it is the covariance of stabilizers noted after Definition~\ref{def:config}.

For the count, a Clifford gate rewrites each of the $2n$ rows in one application of a rule of Table~\ref{tab:rules}, plus at most one scalar fusion. This gives $\mathcal{O}(n)$ rewrites per gate and $\mathcal{O}(t\cdot n)$ in total. A measurement first requires the commutation tests $\varepsilon(D^{z}_i, Z_a)$ and $\varepsilon(D^{x}_i, Z_a)$ for all $i$, which is $2n$ tests. Since $Z_a$ is the identity on every wire but $a$, at most one rule on a single wire fires per test by Lemma~\ref{lem:commtest}, so each test costs $\mathcal{O}(1)$ rewrites and all of them $\mathcal{O}(n)$. It then requires either the product of at most $n$ rows in M1, or at most $2n$ row updates in M2. Each product of two rows is one application of M0, at most $2n+1$ steps by Lemma~\ref{lem:M0}, so either case takes $\mathcal{O}(n^2)$ rewrites, more than the tests. A measurement therefore costs $\mathcal{O}(n^2)$ rewrites and $m$ of them cost $\mathcal{O}(m\cdot n^2)$. A classically controlled Pauli correction costs $\mathcal{O}(n^2)$ by M3, and since there is at most one per measurement, the $m$ of them add at most the same term. Summing gives the stated bound. Each rule of Table~\ref{tab:rules} touches at most two wires, so a rewrite takes a constant number of machine operations. The place where the next rule applies is known from the gate just applied or the wire being reduced, so no search through the diagram is needed. Copying rows costs $\mathcal{O}(n^2)$ operations per measurement or correction. The rewrite bound is therefore, up to a constant factor, a bound on the classical running time.
\end{proof}

\begin{proof}[Proof of Proposition~\ref{prop:symbolic}]
The Pauli boxes of a row are changed only by the rules of Table~\ref{tab:rules}, by rule G and by rule M2, none of which reads a scalar. Rule M3 changes scalars only and M1 changes no row. Hence $\mathcal{A}$, $\mathcal{B}$, the pivot $p$ and the choice between M1 and M2 are the same on every branch. Every symbolic rule followed by substituting the outcome values gives the same result as substituting first and then applying the corresponding rule of Definition~\ref{def:measrules}, since substitution is a homomorphism of scalar groups. For M1 the outcome computed on a branch is $c_j\oplus\tau_j$ with the branch's outcomes substituted, which is the value the recorded detector assigns to $s_j$. This proves the statement about branches. Termination follows from the order $\nu$ of the proof of Proposition~\ref{prop:meas-confluence}, which reads neither scalar labels nor $L$. For confluence, the rules of Table~\ref{tab:rules} remain canonical on rows with symbolic labels. Lemma~\ref{lem:semantic} applies with $[\,\cdot\,]$ read as a function of the values of the symbols. Every rule is sound for every assignment, and two normal forms that agree for every assignment have the same boxes, the same $\lambda$ and the same parity $\tau$. The (G), (M) and (P) steps are determined by the first letter of $w$ as before. An (M) step appends to $L$ a detector determined by the reduced configuration it acts on, and no other rule changes $L$. The argument of Proposition~\ref{prop:meas-confluence} then applies. The rewrite bound of Theorem~\ref{theorem:gk} still holds, since no symbolic rule takes more rewrites than the rule it replaces. A fusion of two symbolic labels, which are vectors of $m$ bits, costs $\mathcal{O}(m)$ bit operations instead of $\mathcal{O}(1)$.
\end{proof}

\begin{proof}[Proof of Corollary~\ref{cor:detectors}]
The detectors hold on every branch by Proposition~\ref{prop:symbolic}. After the substitutions made by M1, every $\tau_j$ is a parity of symbols of measurements treated by M2. Each recorded detector therefore contains its own $s_j$ and no other symbol of a measurement treated by M1, so the $m_{\mathrm{det}}$ detectors are linearly independent. By Proposition~\ref{prop:meas-correct}(ii) the outcome of each measurement treated by M2 is uniformly distributed whatever the earlier outcomes, so these outcomes take all $2^{m-m_{\mathrm{det}}}$ combinations of values. The outcome strings of the circuit form an affine subspace of $\mathbb{F}_2^m$ of dimension $m-m_{\mathrm{det}}$. The equations holding on it form a space of dimension $m_{\mathrm{det}}$, which the independent recorded detectors therefore span.
\end{proof}

\section{Scalar updates of the gates}\label{app:gates}
Table~\ref{tab:adjoint} lists, for every gate of \ultsim's gate set, the adjoint columns it changes (equation~\eqref{eq:gates}) and the update of their stored scalars. Here $k$ is the phase exponent of Lemma~\ref{lem:ycount} for the product written, and $k_1$, $k_2$ are those of the two products of a two-qubit gate in the order written. The numeric and symbolic parts are $\hat s$ and $\hat\tau$, indexed $q$ for $\Zhat{q}$ and $n+q$ for $\Xhat{q}$, and $\delta$ is the Kronecker delta.
\begin{table}[htb]\centering
\caption{Adjoint columns and scalars under the gates, with $k$ the phase exponent of Lemma~\ref{lem:ycount}. Products are of commuting strings ($k$ even) except for $S,S^\dagger$ ($k$ odd).}\label{tab:adjoint}
\small
\begin{adjustbox}{max width=\linewidth}
\begin{tabular}{lll}
\toprule
gate & columns & scalars \\
\midrule
$H_a$ & $\Zhat{a}\leftrightarrow\Xhat{a}$ & $(\hat s_a,\hat\tau_a)\leftrightarrow(\hat s_{n+a},\hat\tau_{n+a})$ \\
$S_a$ & $\Xhat{a}\mapsto\Xhat{a}\oplus\Zhat{a}$ & $\hat s_{n+a}\mapsto\hat s_{n+a}\oplus\hat s_a\oplus\delta_{k,3}$, $\hat\tau_{n+a}\mapsto\hat\tau_{n+a}\oplus\hat\tau_a$ \\
$S^\dagger_a$ & same & $\hat s_{n+a}\mapsto\hat s_{n+a}\oplus\hat s_a\oplus\delta_{k,1}$, $\hat\tau_{n+a}\mapsto\hat\tau_{n+a}\oplus\hat\tau_a$ \\
$X_a$, $Z_a$, $Y_a$ & none & $\hat s_a\mapsto\hat s_a\oplus1$, resp.\ $\hat s_{n+a}\mapsto\hat s_{n+a}\oplus1$, resp.\ both \\
$C(X)_{c\to t}$ & $\Zhat{t}\mapsto\Zhat{t}\oplus\Zhat{c}$, $\Xhat{c}\mapsto\Xhat{c}\oplus\Xhat{t}$ & $\hat s_t\mapsto\hat s_t\oplus\hat s_c\oplus\delta_{k_1,2}$, $\hat s_{n+c}\mapsto\hat s_{n+c}\oplus\hat s_{n+t}\oplus\delta_{k_2,2}$, $\hat\tau$ likewise \\
$C(Z)_{a,b}$ & $\Xhat{a}\mapsto\Xhat{a}\oplus\Zhat{b}$, $\Xhat{b}\mapsto\Xhat{b}\oplus\Zhat{a}$ & $\hat s_{n+a}\mapsto\hat s_{n+a}\oplus\hat s_b\oplus\delta_{k_1,2}$, $\hat s_{n+b}\mapsto\hat s_{n+b}\oplus\hat s_a\oplus\delta_{k_2,2}$, $\hat\tau$ likewise \\
$\mathrm{SWAP}_{a,b}$ & both pairs exchanged & exchanged \\
\bottomrule
\end{tabular}
\end{adjustbox}
\end{table}

\section{The collapse pass}\label{app:collapse}
This appendix spells out how one adjoint column is carried through one collapse in a single pass over its words, as Lemma~\ref{lem:sign} allows. The bits are packed 256 wires per vector of four machine words, so every operation below acts on 256 wires at once, and every operation inside the pass is bitwise, with no carry between wires.

\begin{enumerate}
\item \emph{What the pass receives.} The column, as its bit vectors $x$ and $z$ over the wires, and the collapse, as the data of its Clifford $V$ of Proposition~\ref{prop:collapse}: the pivot $p$, the masks $\mathcal{A}'$ and $\mathcal{B}'$ (one bit per wire), the choice $h_p$ and the sign $f$. The column needs the full pass only when its bit $x_p$ is $1$. Otherwise, by Lemma~\ref{lem:pivotbits}, only its two bits on wire $p$ change, and the pass writes those and stops.

\item \emph{The bits.} Conjugation by the $C(X)$ gates maps $x_k$ to $x_k\oplus x_p$ for $k\in \mathcal{A}'$, and $x_p=1$, so the step is $x\mapsto x\oplus \mathcal{A}'$, vector by vector. Conjugation by the $C(Z)$ gates maps $z_j$ to $z_j\oplus x_p$ for $j\in \mathcal{B}'$, so that step is $z\mapsto z\oplus \mathcal{B}'$. The bit $z_p$, which both steps also move, is set at the end.

\item \emph{What the sign needs.} By Lemma~\ref{lem:sign} the two steps flip the sign by
\[
\Big(\bigoplus_{k\in \mathcal{A}'} z_k(1\oplus x_k\oplus z_p)\Big)\oplus\binom{\eta}{2}\quad\text{and}\quad\Big(\bigoplus_{j\in \mathcal{B}'} x'_j(z'_p\oplus z_j)\Big)\oplus\binom{\eta'}{2},
\]
with $\eta$ the number of wires of $\mathcal{A}'$ carrying $z=1$, $\eta'$ the number of wires of $\mathcal{B}'$ carrying $x'=1$ after the first step, and $z'_p=z_p\oplus\eta$. Once the products are expanded, the sign needs only $\eta$, $\eta'$, the parity of the bilinear terms $\bigoplus_{k\in \mathcal{A}'}z_kx_k\oplus\bigoplus_{j\in \mathcal{B}'}x'_jz_j$, and the two pair counts $\binom{\eta}{2}$ and $\binom{\eta'}{2}$ modulo $2$.

\item \emph{Four accumulators collect them during the pass.} For the $r$-th vector of the column, with bits $x_r$ and $z_r$ and mask bits $\mathcal{A}'_r$ and $\mathcal{B}'_r$, let $t_1=z_r\mathcal{A}'_r$ mark the wires of $\mathcal{A}'$ with $z=1$, the ones $\eta$ counts. Let $t_2=x'_r\mathcal{B}'_r$, with $x'_r=x_r\oplus \mathcal{A}'_r$, mark the wires of $\mathcal{B}'$ with $x'=1$, the ones $\eta'$ counts. Four 256-bit vectors, all zero at the start, are updated as
\[
\pi\mapsto\pi\oplus t_1,\qquad \pi'\mapsto\pi'\oplus t_2,\qquad \theta\mapsto\theta\oplus\pi t_1\oplus\pi' t_2,\qquad \beta\mapsto\beta\oplus t_1x_r\oplus t_2z_r,
\]
where $\theta$ is updated with the values of $\pi$ and $\pi'$ before their own update. Lane by lane (a lane is one of the 256 bit positions of a vector), $\pi$ and $\pi'$ hold the parity of the ones seen so far. The vector $\theta$ counts, modulo $2$, the pairs completed within the lane, since a new one completes a pair exactly when the lane already holds an odd number. The vector $\beta$ holds the bilinear terms, taken with the bits $x_r$ and $z_r$ the vector had before the step. The bits themselves are written in the same pass, $x_r\mapsto x'_r$ and $z_r\mapsto z_r\oplus \mathcal{B}'_r$.

\item \emph{After the pass.} The numbers of ones $|\pi|$, $|\pi'|$, $|\theta|$ and $|\beta|$ are counted once per column. Then $\eta\equiv|\pi|$ and $\eta'\equiv|\pi'|$ modulo $2$, and the pairs split into pairs within a lane, counted by $|\theta|$, and pairs across lanes, counted by $\lfloor|\pi|/2\rfloor$ and $\lfloor|\pi'|/2\rfloor$ modulo $2$. Here $\lfloor\cdot\rfloor$ rounds down, and the number of pairs among $c$ ones is $\lfloor c/2\rfloor$ modulo $2$. With $\bar z_p=1\oplus z_p$ and every term taken modulo $2$, the sign flips by
\[
|\beta|\oplus\bar z_p\,\eta\oplus(z_p\oplus\eta)\,\eta'\oplus\lfloor|\pi|/2\rfloor\oplus\lfloor|\pi'|/2\rfloor\oplus|\theta|,
\]
which is the sum of the two flips of item 3. Then $h_p$ and $X_p^f$ act on wire $p$ alone. The sign flips once more by the new bit $z_p$ if $h_p=H$, and by $f$. The two bits on wire $p$ are set as Lemma~\ref{lem:pivotbits} says.
\end{enumerate}

\end{document}